\documentclass[journal,10pt]{IEEEtran}
\usepackage{amsmath,amssymb,bm,amsthm,booktabs,array,graphicx,multirow}
\usepackage{algorithm,algorithmic}
\usepackage{cite}
\usepackage{xcolor}
\makeatletter\renewcommand\float@makebox[1]{\color@vbox\normalcolor\vbox{\hsize=#1 \@parboxrestore\@fs@pre\@fs@iftopcapt\ifvoid\@floatcapt\else\unvbox\@floatcapt\par\@fs@mid\fi\unvbox\@currbox\else\unvbox\@currbox\ifvoid\@floatcapt\else\par\@fs@mid\unvbox\@floatcapt\fi\fi\par\@fs@post\vskip\z@}\color@endbox}\makeatother%
\AtBeginDocument{}
\usepackage{tikz}
\usetikzlibrary{arrows.meta,calc,decorations.pathreplacing,shapes.geometric,intersections}
\usepackage[hidelinks]{hyperref}
\definecolor{cblue}{HTML}{0072B2}
\definecolor{corange}{HTML}{D55E00}
\tikzset{
 vsafig/.style={font=\fontsize{8}{9}\selectfont,>={Latex[length=4pt,width=3pt]}},
 tx/.style={star,star points=5,star point ratio=2.3,draw=black,fill=gray!25,line width=0.4pt,inner sep=1.3pt},
 imsrc/.style={circle,draw=black,fill=black,inner sep=1.3pt},
 estvs/.style={diamond,draw=black,fill=#1,line width=0.4pt,inner sep=1.5pt},
 acq/.style={draw=gray!60,fill=cblue!25,line width=0.25pt},
 una/.style={draw=gray!60,fill=white,line width=0.25pt},
 query/.style={draw=black,fill=white,line width=0.8pt},
 anch/.style={draw=black,fill=cblue!35,line width=0.4pt},
 grid/.style={draw=gray!30,line width=0.25pt},
 cons/.style={line width=0.4pt,densely dashed},
 main/.style={line width=0.6pt}
}
\graphicspath{{figures/}}
\newcommand{\vct}[1]{\bm{#1}}
\newcommand{\HH}{\mathrm H}
\newcommand{\T}{\mathsf T}
\newcommand{\Real}{\mathbb R}
\newcommand{\Sphere}{\mathbb S^2}
\newcommand{\calA}{\mathcal A}
\newcommand{\calV}{\mathcal V}
\newcommand{\calU}{\mathcal U}
\newcommand{\calX}{\mathcal X}
\newtheorem{proposition}{Proposition}

\title{Virtual Scatterer Modeling for Double-Directional Angular Channel Knowledge Map Construction}
\author{Zixiang~Ren,~\IEEEmembership{Member,~IEEE,} and~Rui~Zhang,~\IEEEmembership{Fellow,~IEEE}%
\thanks{Z. Ren and R. Zhang are with the Department of Electrical and Computer Engineering, National University of Singapore, Singapore 117583 (e-mail: zixiang\_ren@nus.edu.sg; elezhang@nus.edu.sg).}}

\begin{document}
\maketitle
\begin{abstract}
A double-directional angular channel knowledge map (CKM) stores the power over paired departure and arrival directions at each location, enabling training-free beam alignment at both ends. In this paper, we construct this map from beam-pair powers measured at sparse locations. However, only a limited number of beam pairs can be measured at each location, which yields a coarse resolution of the paired directions. Moreover, the beam-pair powers vary with location since the paired directions of each path change, which makes them difficult to predict by interpolation methods. To address these challenges, we propose a virtual scatterer (VS)-based approach, in which the VSs determine the paired directions at any location. Specifically, we model each reflected path by an image VS, which is the mirror image of the base station (BS) across the reflecting surfaces. For the image VSs, each departure direction is obtained by reflecting the arrival direction, so that both directions change with location. The other paths, such as the diffracted and scattered paths, are modeled by equivalent VSs, each of which has a location and a fixed departure direction. Then, we propose a ray-guided extension method to predict the power of each path at unmeasured locations from the measurements along the same ray from its VS. The constructed CKM characterizes the environment-dependent power over directions rather than the array-dependent beam-pair powers, and is thus directly applicable to other arrays. Furthermore, we develop an algorithm to estimate the VSs from the measurements. In this algorithm, we first locate the image VSs by matching the candidate locations to all measurements jointly, and then place the equivalent VSs according to the paired directions extracted from the residual power. Ray-tracing results show that the proposed map attains a much lower beam-selection loss than interpolation and neural-field benchmarks at all tested measurement densities, and is applicable to different arrays without the need for new measurements.
\end{abstract}


\section{Introduction}\label{sec:intro}
\IEEEPARstart{A}{} channel knowledge map (CKM) is a site-specific database of channel knowledge indexed by the transmitter and/or receiver locations, which supports environment-aware wireless communications by reducing or even eliminating real-time channel training~\cite{zeng2021toward,zeng2024tutorial,ren2026construction}. Among various CKMs, the channel gain map stores only the received power at each location~\cite{bi2019engineering,zhang2021radiomap}, and thus provides no directional information. In contrast, an angular CKM stores the angular power spectrum (APS) at each location, which enables training-free beam alignment~\cite{wu2022hybrid,dai2024prototype} and beam prediction~\cite{guo2025neural,wang2026radiodiff}. When both the base station (BS) and the user employ directional beams, the transmit and receive beams need to be aligned with the departure and arrival directions of the same path, respectively. As such, beam alignment at both ends requires the knowledge of the paired departure and arrival directions of each path. However, the APS at the BS or the user characterizes the power over the directions at one end only, and thus cannot capture the pairing between the departure and arrival directions of each path. This pairing is retained by the double-directional channel model in~\cite{steinbauer2001double}, which describes each path by its angle of departure (AoD) at the BS and its angle of arrival (AoA) at the user. The power spectrum over both directions is referred to as the \emph{double-directional APS}. A double-directional angular CKM stores this spectrum at each location, so that the two ends select a beam pair without searching over all beam pairs~\cite{giordani2019tutorial}.

Since measuring the powers of all beam pairs at every location incurs prohibitive overhead, the map needs to be constructed from the measurements at a small number of sparsely sampled locations. Such map construction is challenging due to the following two reasons. First, each measurement only provides the received powers of the codebook beam pairs for a specific array configuration, which resolve the directions to the beamwidths and cannot be directly applied to other arrays. Second, although the environment is fixed, the AoD and the AoA of each path may vary jointly with the user location, since the reflection point of a path moves along the reflecting surface with the user. Moreover, obstacles can block any path including the line-of-sight (LoS) path, so that the beam pairs measured at one location do not apply to another.

Existing methods for angular CKM construction can be generally categorized into three classes. Specifically, the first class adopted spatial interpolation such as inverse distance weighting (IDW) and Kriging~\cite{romero2022radiomap} for the power of each beam or each beam pair~\cite{ha2024radio}, and the inverse fingerprinting method in~\cite{va2018inverse} stored candidate beam pairs for each location. However, these methods were restricted to the beam pairs of the measured arrays and did not model how the AoD and the AoA change with location. The second class computed the AoD and the AoA of each path by ray tracing~\cite{yun2015raytracing,hoydis2023sionna,wu2022hybrid}, which requires accurate geometry and material information. The third class learned the map from data by deep neural networks~\cite{levie2021radiounet,wang2025radiodiff,fu2025ckmdiff} or radio-frequency radiance fields~\cite{zhao2023nerf2,lu2024newrf,wen2025wrfgsplus}, which were extended to predict the powers of the BS beams~\cite{zhao2026beamckmdiff}, the receive-side APS~\cite{wang2026radiodiff}, and the AoD and AoA maps~\cite{mo2024aodmap,lou2025wgnn}. In particular, the neural beam field in~\cite{guo2025neural} learned the paired directions and powers of the paths from the powers of the BS beams received by a single-antenna user. Moreover, the bidirectional Gaussian splatting in~\cite{zhou2025biwgs} learned a set of Gaussian primitives with bidirectional scattering patterns from channel vectors. However, these learning-based methods required offline training on many scenes or dense measurements of the target scene.

A compact alternative is the \emph{virtual scatterer} (VS) model, which describes the channel by a set of effective point sources estimated from on-site measurements~\cite{sun2025scatterer,sun2026channel,sun2026reconstruction}. The bidirectional VS model in~\cite{ma2026x2x} predicted scalar channel gains for varying transmitter and receiver locations, and the receive-side VS model in~\cite{ren2026vsaps} predicted the AoA of each reflected path from the location of its VS. However, these VS models cannot predict the double-directional APS.

To overcome the above issues, we propose a VS-based approach to double-directional angular CKM construction. Instead of interpolating the measured beam-pair powers, the map computes the paired directions at any location from the geometry of the VSs. Specifically, we model the direct path by the BS and the reflected paths by the mirror images of the BS across the reflecting surfaces, which are termed \emph{image VSs}. The AoD of each of these paths is obtained from its AoA through the reflections, so that both directions change with location. In addition, the other paths are modeled by \emph{equivalent VSs}, each of which has a location and a fixed AoD estimated from the measurements. Different from the receive-side VS model in~\cite{ren2026vsaps}, the VSs in this paper also determine the AoD. The main contributions of this paper are summarized as follows.
\begin{itemize}
\item We formulate double-directional angular CKM construction from the beam-pair powers measured at sparse locations, and bound the cross term between two paths by a spatial phase average and the beam patterns at both ends.
\item We propose a VS-based approach to double-directional angular CKM construction, in which the map extends the power of each VS along its rays and yields a nonnegative double-directional APS, from which the beam-pair powers of other arrays follow.
\item We then analyze the VS model to justify the VS representation and to provide guidelines for the algorithm design. Specifically, we show that the paired directions observed at a single location are sufficient to locate a single-reflection VS, and that the power of a path measured at one location determines its power at the other locations along the ray from its VS. Based on these results, we develop a construction algorithm that locates the image VSs by matching candidate locations to all measurements jointly and places the equivalent VSs from the paired directions of the residual power, where their number and the rule for extending the VS powers are selected by a leave-one-out (LOO) loss.
\item We evaluate the proposed map by ray tracing in an indoor office and an outdoor National University of Singapore (NUS) campus with three BS locations each. The results show that the proposed map attains a much lower beam-selection loss than IDW in the logarithmic domain (Log-IDW), Kriging, separable beam-pair interpolation, and a generic neural field (NF) when only a small fraction of the locations is measured. Moreover, the proposed map is directly applicable to other arrays without new measurements, and attains a much lower loss than separable interpolation at both ends.
\end{itemize}

\emph{Notation:} $(\cdot)^\T$, $(\cdot)^\HH$, and $(\cdot)^*$ denote the transpose, the Hermitian transpose, and the conjugate, respectively; $\Real_+$ and $\Sphere$ denote the set of nonnegative real numbers and the unit sphere in $\Real^3$, respectively; $\|\cdot\|$, $\|\cdot\|_F$, $\langle\cdot,\cdot\rangle_F$, and $|\mathcal S|$ denote the Euclidean norm, the Frobenius norm, the Frobenius inner product, and the cardinality, respectively; and $\jmath=\sqrt{-1}$.

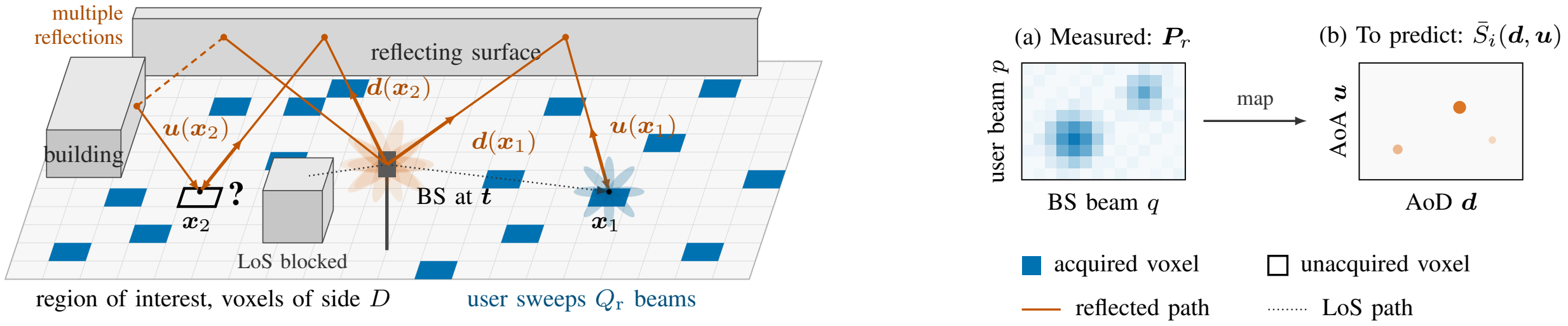
\begin{figure*}[t]\centering
\resizebox{0.9\textwidth}{!}{\begin{tikzpicture}[vsafig,font=\fontsize{8}{9.5}\selectfont,
  x={(0.86cm,0cm)}, y={(0.14cm,0.42cm)}, z={(0cm,0.55cm)}]
 \fill[gray!6] (0,0,0)--(10,0,0)--(10,6,0)--(0,6,0)--cycle;
 \foreach \i in {0,0.5,...,10}{\draw[gray!28,line width=0.2pt] (\i,0,0)--(\i,6,0);}
 \foreach \j in {0,0.5,...,6}{\draw[gray!28,line width=0.2pt] (0,\j,0)--(10,\j,0);}
 \draw[gray!60,line width=0.4pt] (0,0,0)--(10,0,0)--(10,6,0)--(0,6,0)--cycle;
 \foreach \px/\py in {0.5/0.5,1.5/1,2/4.5,3/3,3.5/5,3/4.5,5.5/0,6/2.5,6.5/4.5,6.5/1,7.5/2,8/3.5,8.5/5,9/0.5,9.5/2.5,1/2}
   {\fill[cblue] (\px,\py,0)--(\px+0.5,\py,0)--(\px+0.5,\py+0.5,0)--(\px,\py+0.5,0)--cycle;}
 \draw[black,line width=0.9pt] (2,2,0)--(2.5,2,0)--(2.5,2.5,0)--(2,2.5,0)--cycle;
 \fill[gray!32] (0.8,5.6,0)--(9.2,5.6,0)--(9.2,5.6,1.2)--(0.8,5.6,1.2)--cycle;
 \fill[gray!20] (0.8,5.6,1.2)--(9.2,5.6,1.2)--(9.2,5.9,1.2)--(0.8,5.9,1.2)--cycle;
 \draw[gray!60!black,line width=0.35pt] (0.8,5.6,0)--(9.2,5.6,0)--(9.2,5.6,1.2)--(0.8,5.6,1.2)--cycle
   (0.8,5.6,1.2)--(0.8,5.9,1.2)--(9.2,5.9,1.2)--(9.2,5.6,1.2);
 \node[gray!30!black] at (5.15,5.6,0.45) {reflecting surface};
 \def\cxa{0.1}\def\cxb{1.1}\def\cya{2.8}\def\cyb{4.8}\def\ch{1.0}
 \fill[gray!45] (\cxa,\cya,0)--(\cxb,\cya,0)--(\cxb,\cya,\ch)--(\cxa,\cya,\ch)--cycle;
 \fill[gray!30] (\cxb,\cya,0)--(\cxb,\cyb,0)--(\cxb,\cyb,\ch)--(\cxb,\cya,\ch)--cycle;
 \fill[gray!18] (\cxa,\cya,\ch)--(\cxb,\cya,\ch)--(\cxb,\cyb,\ch)--(\cxa,\cyb,\ch)--cycle;
 \draw[gray!60!black,line width=0.35pt] (\cxa,\cya,0)--(\cxb,\cya,0)--(\cxb,\cyb,0)
   (\cxa,\cya,0)--(\cxa,\cya,\ch)--(\cxb,\cya,\ch)--(\cxb,\cyb,\ch)--(\cxa,\cyb,\ch)--(\cxa,\cya,\ch)
   (\cxb,\cya,0)--(\cxb,\cya,\ch) (\cxb,\cyb,0)--(\cxb,\cyb,\ch);
 \node[gray!30!black] at (0.6,2.8,0.45) {building};
 \def\bxa{3.3}\def\bxb{4.1}\def\bya{1.0}\def\byb{1.9}\def\bh{1.1}
 \fill[gray!45] (\bxa,\bya,0)--(\bxb,\bya,0)--(\bxb,\bya,\bh)--(\bxa,\bya,\bh)--cycle;
 \fill[gray!30] (\bxb,\bya,0)--(\bxb,\byb,0)--(\bxb,\byb,\bh)--(\bxb,\bya,\bh)--cycle;
 \fill[gray!18] (\bxa,\bya,\bh)--(\bxb,\bya,\bh)--(\bxb,\byb,\bh)--(\bxa,\byb,\bh)--cycle;
 \draw[gray!60!black,line width=0.35pt] (\bxa,\bya,0)--(\bxb,\bya,0)--(\bxb,\byb,0)
   (\bxa,\bya,0)--(\bxa,\bya,\bh)--(\bxb,\bya,\bh)--(\bxb,\byb,\bh)--(\bxa,\byb,\bh)--(\bxa,\bya,\bh)
   (\bxb,\bya,0)--(\bxb,\bya,\bh) (\bxb,\byb,0)--(\bxb,\byb,\bh);
 \node[gray!40!black,font=\fontsize{7}{8}\selectfont,anchor=north] at (3.7,1.0,0) {LoS blocked};
 \coordinate (T) at (5.0,0.8,1.8);
 \coordinate (X1) at (7.75,2.25,0.12);
 \coordinate (X2) at (2.25,2.25,0.12);
 \coordinate (P1) at (6.620,5.6,0.811);
 \coordinate (P2) at (3.380,5.6,0.811);
 \coordinate (Q1) at (2.026,5.6,0.811);
 \coordinate (Q2) at (1.1,4.106,0.503);
 \draw[gray!55!black,line width=1.1pt] (5.0,0.8,0)--(5.0,0.8,1.7);
 \begin{scope}[shift={(T)}]
  \foreach \ang/\op in {-35/0.10,0/0.13,35/0.10,72/0.13,110/0.10,145/0.13,180/0.10,215/0.12}{
   \fill[corange,opacity=\op,rotate=\ang] (0.05,0) ellipse (0.5cm and 0.1cm);}
 \end{scope}
 \fill[gray!70!black] ($(T)+(-0.1cm,-0.15cm)$) rectangle ($(T)+(0.1cm,0.15cm)$);
 \node[anchor=west] at ($(T)+(0.22cm,-0.36cm)$) {BS at $\vct t$};
 \draw[gray!40!black,line width=0.5pt,densely dotted,->] (T)--(X1);
 \draw[gray!40!black,line width=0.5pt,densely dotted] (T)--(3.853,1.405,1.1);
 \draw[corange!90!black,line width=0.7pt] (T)--(P1);
 \draw[corange!90!black,line width=0.7pt,->] (P1)--(X1);
 \draw[corange!90!black,line width=0.7pt] (T)--(P2);
 \draw[corange!90!black,line width=0.7pt,->] (P2)--(X2);
 \fill[corange!90!black] (P1) circle (1.1pt) (P2) circle (1.1pt);
 \draw[corange!90!black,line width=0.7pt] (T)--(Q1);
 \draw[corange!90!black,line width=0.7pt,dash pattern=on 2.2pt off 1.6pt] (Q1)--(Q2);
 \draw[corange!90!black,line width=0.7pt,->] (Q2)--(X2);
 \fill[corange!90!black] (Q1) circle (1.1pt) (Q2) circle (1.1pt);
 \node[corange!80!black,font=\fontsize{7}{8}\selectfont,anchor=south east,align=right] at (0.95,4.8,1.05) {multiple\\reflections};
 \draw[->,corange!90!black,line width=1.1pt] (T)--($(T)!1.0cm!(P1)$);
 \draw[->,corange!90!black,line width=1.1pt] (T)--($(T)!1.0cm!(P2)$);
 \node[corange!80!black,anchor=north west] at ($(T)!1.0cm!(P1)+(0.04cm,-0.06cm)$) {$\vct d(\vct x_1)$};
 \node[corange!80!black,anchor=west] at ($(T)!1.0cm!(P2)+(0.08cm,-0.02cm)$) {$\vct d(\vct x_2)$};
 \draw[->,corange!90!black,line width=1.1pt] (X1)--($(X1)!0.8cm!(P1)$);
 \draw[->,corange!90!black,line width=1.1pt] (X2)--($(X2)!0.8cm!(P2)$);
 \node[corange!80!black,anchor=west] at ($(X1)!0.8cm!(P1)+(0.1cm,-0.02cm)$) {$\vct u(\vct x_1)$};
 \node[corange!80!black,anchor=east] at ($(X2)!0.8cm!(P2)+(-0.03cm,0.1cm)$) {$\vct u(\vct x_2)$};
 \begin{scope}[shift={(X1)}]
  \foreach \ang in {0,45,...,315}{\fill[cblue!80!black,opacity=0.25,rotate=\ang] (0.22,0) ellipse (0.22cm and 0.06cm);}
  \fill[black] (0,0) circle (0.9pt);
 \end{scope}
 \fill[black] (X2) circle (0.9pt);
 \node[anchor=north] at (7.75,2.0,0) {$\vct x_1$};
 \node[anchor=north] at (2.25,2.0,0) {$\vct x_2$};
 \node[font=\bfseries\fontsize{11}{11}\selectfont] at ($(X2)+(0.42cm,-0.02cm)$) {?};
 \node[anchor=north,cblue!70!black] at (7.75,0,0) {user sweeps $Q_{\rm r}$ beams};
 \node[anchor=north] at (2.8,0,0) {region of interest, voxels of side $D$};
 \begin{scope}[shift={(11.75cm,1.15cm)},x={(0.135cm,0cm)},y={(0cm,0.135cm)}]
  \foreach \p in {0,...,9}{\foreach \q in {0,...,13}{
    \pgfmathsetmacro{\v}{min(95,max(4,100*exp(-((\p-3)^2+(\q-4)^2)/3.0)+55*exp(-((\p-7)^2+(\q-10)^2)/2.0)+10*mod(\p*7+\q*3,5)/5))}
    \fill[cblue!\v!white] (\q,\p) rectangle ++(1,1);}}
  \draw[line width=0.4pt] (0,0) rectangle (14,10);
  \node[anchor=north] at (7,-0.2) {BS beam $q$};
  \node[anchor=south,rotate=90] at (-0.2,5) {user beam $p$};
  \node[anchor=south,align=center] at (7,10.3) {(a) Measured: $\vct P_r$};
 \end{scope}
 \begin{scope}[shift={(15.65cm,1.15cm)},x={(0.135cm,0cm)},y={(0cm,0.135cm)}]
  \fill[gray!5] (0,0) rectangle (14,10);
  \fill[corange!85] (8.6,6.2) circle (0.55);
  \fill[corange!45] (3.3,2.6) circle (0.42);
  \fill[corange!25] (11.4,3.4) circle (0.32);
  \draw[line width=0.4pt] (0,0) rectangle (14,10);
  \node[anchor=north] at (7,-0.2) {AoD $\vct d$};
  \node[anchor=south,rotate=90] at (-0.2,5) {AoA $\vct u$};
  \node[anchor=south,align=center] at (7,10.3) {(b) To predict: $\bar S_i(\vct d,\vct u)$};
 \end{scope}
 \draw[->,line width=0.7pt,gray!40!black] (13.85cm,1.83cm) -- node[above,font=\fontsize{7}{8}\selectfont]{map} (15.05cm,1.83cm);
 \fill[cblue] (11.75cm,0.05cm) rectangle ++(0.22cm,0.22cm);
 \node[anchor=west] at (12.0cm,0.16cm) {acquired voxel};
 \draw[black,line width=0.7pt] (14.6cm,0.05cm) rectangle ++(0.22cm,0.22cm);
 \node[anchor=west] at (14.85cm,0.16cm) {unacquired voxel};
 \draw[corange!90!black,line width=0.7pt] (11.75cm,-0.35cm)--++(0.45cm,0);
 \node[anchor=west] at (12.25cm,-0.35cm) {reflected path};
 \draw[gray!40!black,line width=0.5pt,densely dotted] (14.6cm,-0.35cm)--++(0.45cm,0);
 \node[anchor=west] at (15.1cm,-0.35cm) {LoS path};
\end{tikzpicture}}
\caption{An illustration of double-directional angular CKM construction from the beam-pair powers measured at a few acquired voxels, where the paths reflected by the same surface to $\vct x_1$ and $\vct x_2$ depart from the BS in different directions.}
\label{fig:problem}
\end{figure*}

\section{System Model and Problem Formulation}\label{sec:model}
In this section, we first introduce the channel model and the double-directional APS. Then, we describe the beam-pair powers measured in the voxels and present the VS model. Finally, we formulate the problem of map construction.

\subsection{Channel Model and Double-Directional APS}\label{sec:model-ch}
As shown in Fig.~\ref{fig:problem}, we consider a BS at a known location $\vct t\in\Real^3$ and a user at $\vct x\in\calX$, where $\calX\subset\Real^3$ denotes the region of interest. The BS and the user are equipped with arrays of $N_{\rm t}$ and $N_{\rm r}$ elements centered at $\vct t$ and $\vct x$, respectively. Let $\vct d\in\Sphere$ denote a departure direction pointing from the BS along the departing wave, and let $\vct u\in\Sphere$ denote an arrival direction pointing from the user towards the source of the arriving wave. Let $\vct a_{\rm t}(\vct d)\in\mathbb C^{N_{\rm t}}$ and $\vct a_{\rm r}(\vct u)\in\mathbb C^{N_{\rm r}}$ denote the steering vectors of the two arrays in a global coordinate system, which are determined by the array geometries and the element patterns.

Suppose that the signal reaches the user over $L(\vct x)$ paths, and let $b_\ell(\vct x)\in\mathbb C$, $\vct d_\ell(\vct x)\in\Sphere$, and $\vct u_\ell(\vct x)\in\Sphere$ denote the complex gain, the AoD, and the AoA of path $\ell$, respectively. Under the narrowband and planar-wavefront assumptions, the channel matrix is given by
\begin{equation}
 \vct H(\vct x)=\sum_{\ell=1}^{L(\vct x)}b_\ell(\vct x)\,\vct a_{\rm r}\big(\vct u_\ell(\vct x)\big)\vct a_{\rm t}^\HH\big(\vct d_\ell(\vct x)\big).
 \label{eq:channel}
\end{equation}

In~\eqref{eq:channel}, the phase of each path changes by $2\pi$ when the path length changes by the wavelength $\lambda$, so that the phase differences between the paths vary rapidly in space and result in fluctuations of the received power over distances of a wavelength. In contrast, the power and the directions of each path vary much more slowly with the user location. Since these quantities can be predicted from the measurements at other locations whereas the phases cannot, we characterize the channel by its power over the paired directions. Following~\cite{steinbauer2001double}, the double-directional APS at $\vct x$ is defined as
\begin{equation}
 S(\vct x;\vct d,\vct u)=\sum_{\ell=1}^{L(\vct x)}|b_\ell(\vct x)|^2\,\delta\big(\vct d-\vct d_\ell(\vct x)\big)\,\delta\big(\vct u-\vct u_\ell(\vct x)\big),
 \label{eq:aps}
\end{equation}
where $\delta(\cdot)$ denotes the Dirac delta function on $\Sphere$.

\subsection{Voxels and Beam-Pair Powers}\label{sec:model-meas}
To suppress the phase-dependent fluctuations, the map characterizes the power averaged over a small region instead of that at a single location, similar to the local mean power in~\cite{lee1985estimate}. To this end, the region $\calX$ is partitioned into $I$ cubic \emph{voxels} of side $D$, and the center of voxel $i$ is denoted by $\vct x_i$. In voxel $i$, $M$ sample points $\{\vct x_{im}\}_{m=1}^M$ are drawn independently and uniformly at random and are fixed before the measurements.

The beam-pair powers are measured by beam sweeps, in which the BS and the user adopt codebooks of $Q_{\rm t}$ and $Q_{\rm r}$ beams with unit-norm beamforming vectors $\{\vct f_q\}_{q=1}^{Q_{\rm t}}$ and $\{\vct w_p\}_{p=1}^{Q_{\rm r}}$, respectively. The received powers are normalized by the transmit power and the maximum array gain $N_{\rm t}N_{\rm r}$ and then averaged over the sample points, which yields the beam-pair power matrix $\vct P_i\in\Real_+^{Q_{\rm r}\times Q_{\rm t}}$ with entries
\begin{equation}
 [\vct P_i]_{pq}=\frac1{MN_{\rm t}N_{\rm r}}\sum_{m=1}^M\big|\vct w_p^\HH\vct H(\vct x_{im})\vct f_q\big|^2.
 \label{eq:sweep}
\end{equation}

Let $g_{{\rm t},q}(\vct d)=|\vct a_{\rm t}^\HH(\vct d)\vct f_q|^2/N_{\rm t}$ and $g_{{\rm r},p}(\vct u)=|\vct w_p^\HH\vct a_{\rm r}(\vct u)|^2/N_{\rm r}$ denote the normalized beam patterns of BS beam $q$ and user beam $p$, respectively, and let $\vct g_{\rm t}(\vct d)\in\Real_+^{Q_{\rm t}}$ and $\vct g_{\rm r}(\vct u)\in\Real_+^{Q_{\rm r}}$ denote their collections. By substituting~\eqref{eq:channel} into~\eqref{eq:sweep}, $\vct P_i$ can be decomposed as $\vct P_i=\bar{\vct P}_i+\vct C_i$, where
\begin{align}
 \bar{\vct P}_i&=\frac1M\sum_{m=1}^M\sum_{\ell=1}^{L(\vct x_{im})}|b_\ell(\vct x_{im})|^2\nonumber\\
 &\qquad\times\vct g_{\rm r}\big(\vct u_\ell(\vct x_{im})\big)\vct g_{\rm t}^\T\big(\vct d_\ell(\vct x_{im})\big),\label{eq:pbarsum}\\
 [\vct C_i]_{pq}&=\frac2M\sum_{m=1}^M\sum_{\ell<\ell'}{\rm Re}\big\{b_\ell(\vct x_{im})b_{\ell'}^*(\vct x_{im})\nonumber\\
 &\qquad\qquad\times\psi_{pq\ell}(\vct x_{im})\psi_{pq\ell'}^*(\vct x_{im})\big\},\label{eq:cross}
\end{align}
and $\psi_{pq\ell}(\vct x)=\vct w_p^\HH\vct a_{\rm r}(\vct u_\ell(\vct x))\,\vct a_{\rm t}^\HH(\vct d_\ell(\vct x))\vct f_q/\sqrt{N_{\rm t}N_{\rm r}}$ denotes the normalized gain of beam pair $(p,q)$ for path $\ell$. Specifically, $\bar{\vct P}_i$ is the incoherent sum of the path powers weighted by the beam patterns at both ends, whereas $\vct C_i$ collects the cross terms between different paths, which depend on their phase differences. Based on~\eqref{eq:aps}, $\bar{\vct P}_i$ can be equivalently expressed as
\begin{equation}
 \bar{\vct P}_i=\int_{\Sphere}\!\int_{\Sphere}\bar S_i(\vct d,\vct u)\,\vct g_{\rm r}(\vct u)\vct g_{\rm t}^\T(\vct d)\,\mathrm d\vct d\,\mathrm d\vct u,
 \label{eq:pbar}
\end{equation}
where
\begin{equation}
 \bar S_i(\vct d,\vct u)=\frac1M\sum_{m=1}^MS(\vct x_{im};\vct d,\vct u)
 \label{eq:sbar}
\end{equation}
is referred to as the \emph{voxel-averaged APS} of voxel $i$. Note that $\bar S_i$ depends only on the paths and thus determines $\bar{\vct P}_i$ for any arrays and beams, whereas a beam sweep only observes $\bar S_i$ with the angular resolution of the sweep beams. The cross terms in~\eqref{eq:cross} are bounded in the following proposition.

\begin{proposition}\label{prop:cross}
Consider two paths $\ell\neq\ell'$ whose gain magnitudes and beam responses are constant in voxel $i$ and whose phases change linearly across it with the gradients $2\pi\vct u_\ell/\lambda$ and $2\pi\vct u_{\ell'}/\lambda$, and let $\xi_1$, $\xi_2$, and $\xi_3$ denote the components of $(\vct u_\ell-\vct u_{\ell'})/\lambda$ along the three edges of the voxel. Their contribution to $[\vct C_i]_{pq}$ is at most
\begin{equation}
 2|b_\ell b_{\ell'}|\,|\chi_{i\ell\ell'}|\sqrt{g_{{\rm r},p}(\vct u_\ell)\,g_{{\rm r},p}(\vct u_{\ell'})\,g_{{\rm t},q}(\vct d_\ell)\,g_{{\rm t},q}(\vct d_{\ell'})}
 \label{eq:crossbound}
\end{equation}
in magnitude, where
\begin{equation}
 \chi_{i\ell\ell'}=\frac1M\sum_{m=1}^Me^{\jmath2\pi(\vct u_\ell-\vct u_{\ell'})^\T(\vct x_{im}-\vct x_i)/\lambda}
 \label{eq:chi}
\end{equation}
is the phase average of the two paths. Moreover, $\mathbb E[\chi_{i\ell\ell'}]=\kappa$ and $\mathbb E|\chi_{i\ell\ell'}|^2=\kappa^2+(1-\kappa^2)/M$, where $\kappa=\prod_{j=1}^3{\rm sinc}(D\xi_j)$ and ${\rm sinc}(z)=\sin(\pi z)/(\pi z)$.
\end{proposition}
\begin{proof}
See Appendix~\ref{app:cross}.
\end{proof}

Proposition~\ref{prop:cross} shows that the cross term of two paths is small if the phase average or the beam-pattern product in~\eqref{eq:crossbound} is small. Specifically, the former approaches $\kappa$ as $M$ increases, and $\kappa$ is close to zero if the AoAs differ by several $\lambda/D$ along one edge of the voxel. Moreover, the BS beams reduce the latter when the AoDs of the two paths are separated by more than the main-lobe width. As such, the cross terms are approximately averaged out, and thus we neglect $\vct C_i$ and model the beam-pair power matrix by $\bar{\vct P}_i$ in the sequel.

The beam sweep is performed only at a small subset $\calA\subset\{1,\ldots,I\}$ of acquired voxels, whose measured matrices $\{\vct P_r\}_{r\in\calA}$ are the input of the map construction. Let $\calU=\{1,\ldots,I\}\setminus\calA$ denote the unacquired voxels, and let $\beta=|\calA|/I$ denote the acquisition ratio.

\begin{figure*}[t]\centering
\begin{minipage}[b]{0.335\textwidth}\centering
\begin{tikzpicture}[x=0.66cm,y=0.66cm,vsafig]
 \clip (-2.6,-0.95) rectangle (5.0,3.4);
 \coordinate (S) at (-1.8,1.0); \coordinate (T) at (1.8,1.0); \coordinate (E) at (0,1.75);
 \coordinate (X1) at (3.2,2.45); \coordinate (X2) at (3.6,-0.6);
 \coordinate (Q1) at (0,1.522); \coordinate (Q2) at (0,0.467);
 \fill[gray!12] (E)--(3.96,3.4)--(0,3.4)--cycle;
 \draw[gray!60!black,line width=0.4pt,dotted] (S)--(E)--(3.96,3.4);
 \node[gray!40!black] at (0.75,2.95) {$\alpha_k=0$};
 \draw[line width=1.4pt] (0,-0.75)--(E);
 \draw[->,line width=0.6pt] (0,-0.3)--(0.5,-0.3) node[right,inner sep=1pt] {$\vct n$};
 \draw[gray!60,line width=0.4pt,dotted] (S)--(T);
 \draw[cblue!55,cons] (S)--(Q1) (S)--(Q2);
 \path (S)--(X1) node[pos=0.13,above,sloped,inner sep=3.5pt,text=cblue!80!black] {$\rho_k(\vct x_1)$};
 \draw[corange!90!black,line width=0.55pt] (T)--(Q1); \draw[corange!90!black,line width=0.55pt,densely dashed] (T)--(Q2);
 \draw[cblue,line width=0.55pt] (Q1)--(X1); \draw[cblue,line width=0.55pt,densely dashed] (Q2)--(X2);
 \draw[->,corange!90!black,line width=0.9pt] (T)--($(T)!0.85cm!(Q1)$);
 \draw[->,corange!90!black,line width=0.9pt] (T)--($(T)!0.85cm!(Q2)$);
 \node[corange!90!black,inner sep=1pt] at (1.2,1.66) {$\vct d_k(\vct x_1)$};
 \node[corange!90!black,inner sep=1pt] at (1.2,0.28) {$\vct d_k(\vct x_2)$};
 \draw[->,cblue,line width=0.9pt] (X1)--($(X1)!0.7cm!(Q1)$) node[pos=1,above,inner sep=1.5pt] {$\vct u_k(\vct x_1)$};
 \draw[->,cblue,line width=0.9pt] (X2)--($(X2)!0.7cm!(Q2)$) node[pos=1,below left,inner sep=1pt] {$\vct u_k(\vct x_2)$};
 \node[tx] at (T) {}; \node[anchor=west,inner sep=1pt] at ($(T)+(0.15,-0.05)$) {BS $\vct t$};
 \node[imsrc] at (S) {}; \node[anchor=north] at ($(S)+(0,-0.12)$) {$\vct s_k$};
 \draw[query] ($(X1)+(-0.1,-0.1)$) rectangle ++(0.2,0.2); \node[anchor=north] at ($(X1)+(0,-0.12)$) {$\vct x_1$};
 \draw[query] ($(X2)+(-0.1,-0.1)$) rectangle ++(0.2,0.2); \node[anchor=west] at ($(X2)+(0.14,0)$) {$\vct x_2$};
\end{tikzpicture}\\[1pt]
{\footnotesize (a) Single-reflection VS}
\end{minipage}\hfill
\begin{minipage}[b]{0.31\textwidth}\centering
\begin{tikzpicture}[x=0.66cm,y=0.66cm,vsafig]
 \clip (-2.1,-1.75) rectangle (4.75,2.8);
 \coordinate (T) at (1.2,1.3); \coordinate (SA) at (-1.2,1.3); \coordinate (S) at (-1.2,-1.3);
 \coordinate (X) at (3.6,2.0); \coordinate (PA) at (0,0.475); \coordinate (PB) at (0.691,0);
 \fill[gray!12] (-2.1,-1.75) rectangle (0,2.8); \fill[gray!12] (0,-1.75) rectangle (4.75,0);
 \draw[line width=1.4pt] (0,2.55)--(0,0)--(4.6,0);
 \node[anchor=north east,inner sep=1pt] at (-0.08,2.55) {surface $a$};
 \node[anchor=north east,inner sep=1pt] at (4.6,-0.08) {surface $b$};
 \draw[->,line width=0.6pt] (0,1.95)--(0.5,1.95) node[right,inner sep=1pt] {$\vct n_a$};
 \draw[->,line width=0.6pt] (2.3,0)--(2.3,0.5) node[right,inner sep=1pt] {$\vct n_b$};
 \draw[gray!60,line width=0.4pt,dotted] (T)--(SA)--(S);
 \draw[gray!55,cons] (SA)--(PA);
 \draw[cblue!55,cons] (S)--(PB);
 \draw[corange!90!black,line width=0.55pt] (T)--(PA);
 \draw[gray!50!black,line width=0.55pt] (PA)--(PB);
 \draw[cblue,line width=0.55pt] (PB)--(X);
 \draw[->,corange!90!black,line width=0.9pt] (T)--($(T)!0.8cm!(PA)$);
 \node[corange!90!black,inner sep=1pt] at (0.95,0.72) {$\vct d_k$};
 \draw[->,cblue,line width=0.9pt] (X)--($(X)!0.75cm!(PB)$) node[pos=1,above left,inner sep=1pt] {$\vct u_k$};
 \node[tx] at (T) {}; \node[anchor=west,inner sep=1pt] at ($(T)+(0.15,0.02)$) {BS $\vct t$};
 \node[circle,draw=black,fill=white,inner sep=1.2pt] at (SA) {}; \node[anchor=south] at ($(SA)+(0,0.1)$) {$\vct s_a$};
 \node[imsrc] at (S) {}; \node[anchor=east,inner sep=1pt] at ($(S)+(-0.12,0)$) {$\vct s_k$};
 \node[circle,draw=black,fill=white,inner sep=1.2pt] at (1.2,-1.3) {}; \node[anchor=west,inner sep=1pt] at (1.34,-1.3) {$\vct s_b$};
 \draw[gray!60,line width=0.4pt,dotted] (T)--(1.2,-1.3)--(S);
 \node[anchor=east,inner sep=1pt] at (4.65,-0.95) {$\vct R_k=\vct R_b\vct R_a$};
 \draw[query] ($(X)+(-0.1,-0.1)$) rectangle ++(0.2,0.2); \node[anchor=west] at ($(X)+(0.14,0)$) {$\vct x$};
\end{tikzpicture}\\[1pt]
{\footnotesize (b) Double-reflection VS}
\end{minipage}\hfill
\begin{minipage}[b]{0.32\textwidth}\centering
\begin{tikzpicture}[x=0.66cm,y=0.66cm,vsafig]
 \clip (-2.0,-0.6) rectangle (5.0,3.0);
 \coordinate (T) at (-1.4,0.3); \coordinate (P) at (1.4,1.7);
 \coordinate (X1) at (3.2,2.1); \coordinate (X2) at (4.0,0.25);
 \fill[gray!15] (0.4,1.7) rectangle (1.4,3.0); \draw[gray!60!black,line width=0.5pt] (0.4,1.7)--(1.4,1.7)--(1.4,3.0);
 \node[gray!45!black,anchor=east] at (0.35,2.4) {obstacle};
 \draw[corange!90!black,line width=0.55pt] (T)--(P);
 \draw[cblue,line width=0.55pt] (P)--(X1); \draw[cblue,line width=0.55pt,densely dashed] (P)--(X2);
 \draw[->,corange!90!black,line width=0.9pt] (T)--($(T)!0.8cm!(P)$) node[pos=1,above left,inner sep=1pt] {$\vct e_k$};
 \draw[->,cblue,line width=0.9pt] (X1)--($(X1)!0.65cm!(P)$) node[pos=1,above,inner sep=1.5pt] {$\vct u_k(\vct x_1)$};
 \draw[->,cblue,line width=0.9pt] (X2)--($(X2)!0.65cm!(P)$) node[pos=1,below left,inner sep=1pt] {$\vct u_k(\vct x_2)$};
 \node[tx] at (T) {}; \node[anchor=north] at ($(T)+(0.05,-0.12)$) {BS $\vct t$};
 \node[imsrc] at (P) {}; \node[anchor=north west,inner sep=1pt,fill=white] at ($(P)+(0.1,-0.12)$) {$\vct s_k$};
 \draw[query] ($(X1)+(-0.1,-0.1)$) rectangle ++(0.2,0.2); \node[anchor=north] at ($(X1)+(0,-0.12)$) {$\vct x_1$};
 \draw[query] ($(X2)+(-0.1,-0.1)$) rectangle ++(0.2,0.2); \node[anchor=west] at ($(X2)+(0.14,0)$) {$\vct x_2$};
\end{tikzpicture}\\[1pt]
{\footnotesize (c) Equivalent VS}
\end{minipage}
\\[3pt]
\begin{tikzpicture}[vsafig]
 \draw[corange!90!black,line width=0.55pt] (0,0)--(0.6,0) node[right,black,inner sep=2pt] {departure segment};
 \draw[cblue,line width=0.55pt] (3.4,0)--(4.0,0) node[right,black,inner sep=2pt] {arrival segment ($\vct x_1$)};
 \draw[cblue,line width=0.55pt,densely dashed] (7.3,0)--(7.9,0) node[right,black,inner sep=2pt] {arrival segment ($\vct x_2$)};
 \draw[cblue!55,cons] (11.2,0)--(11.8,0) node[right,black,inner sep=2pt] {arrival ray extended to the VS};
\end{tikzpicture}
\caption{An illustration of the image VSs and the equivalent VSs (top view). (a) Single-reflection VS. (b) Double-reflection VS. (c) Equivalent VS.}
\label{fig:extension}
\end{figure*}
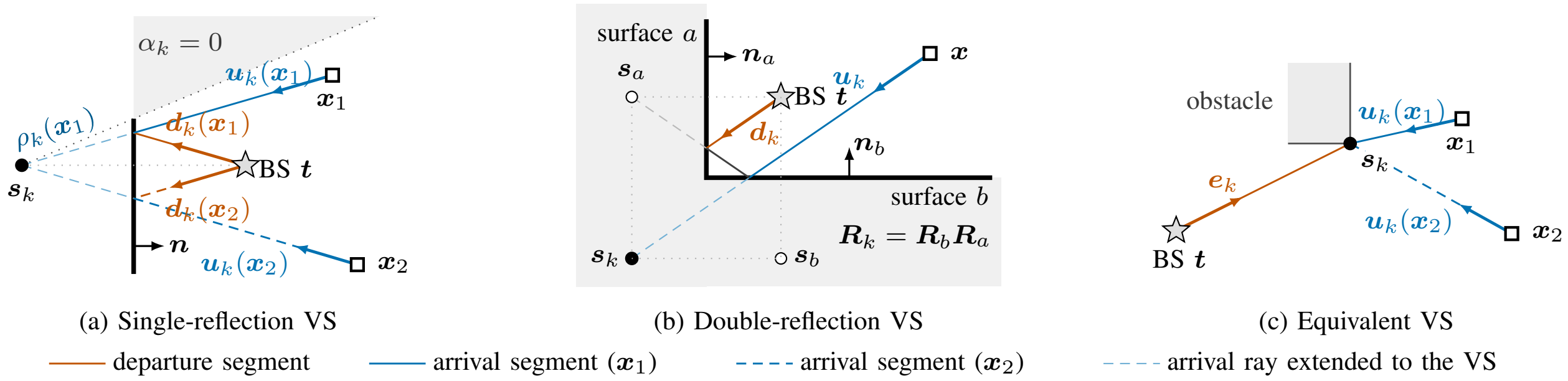

\subsection{VS Model of the Double-Directional APS}\label{sec:model-vs}
Since the paths at different user locations are generated by the same environment, the directions of the paths over the whole region can be determined by the geometry of a set of VSs. As shown in Fig.~\ref{fig:extension}, two types of VSs are considered, namely the image VSs for the reflected paths and the equivalent VSs for the other paths.

\emph{Image VSs:} A path with any number of planar reflections is equivalent to a straight path from an \emph{image source}, which is the image of the BS across the planes of the successive reflecting surfaces~\cite{allen1979image}. Since the BS and the surfaces are fixed, the image source does not move with the user, and thus the image sources are modeled by a set of image VSs as in~\cite{ren2026vsaps}. Let $\vct s_k\in\Real^3$ denote the location of image VS $k$, $k=1,\ldots,K$, and let $\vct n_{k1},\ldots,\vct n_{kJ_k}$ denote the unit normals of the $J_k$ reflecting surfaces of its path, ordered from the BS to the user. At location $\vct x$, the path arrives along the line from $\vct s_k$, and each reflection reverses the normal component of the travel direction. Thus, the AoA and the AoD of the path are given by
\begin{equation}
 \vct u_k(\vct x)=\frac{\vct s_k-\vct x}{\|\vct s_k-\vct x\|},\qquad \vct d_k(\vct x)=-\vct R_k^\T\vct u_k(\vct x),
 \label{eq:vsangles}
\end{equation}
where $\vct R_k=(\vct I-2\vct n_{kJ_k}\vct n_{kJ_k}^\T)\cdots(\vct I-2\vct n_{k1}\vct n_{k1}^\T)$ denotes the orthogonal \emph{reflection matrix}. The pair $(\vct s_k,\vct R_k)$ is referred to as the \emph{geometry} of VS $k$. The BS is indexed by $k=0$ with $\vct s_0=\vct t$ and $\vct R_0=\vct I$, so that the LoS path follows~\eqref{eq:vsangles} as well.

To predict the power of each path at unmeasured locations, the spreading loss determined by the VS location is separated from the path power. Let $b_k(\vct x)$ denote the complex gain of the path associated with VS $k$, whose length is $\rho_k(\vct x)=\|\vct s_k-\vct x\|$ since reflections preserve distances. Accordingly, the \emph{directional coefficient} of VS $k$ is defined as $\alpha_k(\vct x)=\rho_k^2(\vct x)|b_k(\vct x)|^2$, i.e., the path power referred to the unit distance from the VS. On each visible segment of a ray from $\vct s_k$, the reflection points and the incidence angles remain unchanged, and thus $\alpha_k(\vct x)$ is constant, which is referred to as \emph{ray invariance}~\cite{ren2026vsaps}. In contrast, $\alpha_k(\vct x)$ becomes zero if the path is blocked by an obstacle or the ray misses the surface.

Fig.~\ref{fig:extension}(a) illustrates a single-reflection VS at $\vct s$, which is the image of the BS across the reflecting surface with the normal $\vct n(\vct s)=(\vct t-\vct s)/\|\vct t-\vct s\|$, so that its reflection matrix $\vct R(\vct s)=\vct I-2\vct n(\vct s)\vct n^\T(\vct s)$ is determined by its location. When the user moves from $\vct x_1$ to $\vct x_2$, the reflection point moves along the surface, and the AoA and the AoD change accordingly. Note that the BS radiates in all directions, whereas only the ray towards the reflection point reaches $\vct x$, and thus the AoD of an image VS changes with $\vct x$, similar to that of the LoS path. In the shaded region of Fig.~\ref{fig:extension}(a), the ray from the VS does not intersect the reflecting surface, and thus its directional coefficient is zero. Fig.~\ref{fig:extension}(b) illustrates a path that is first reflected by surface $a$ and then by surface $b$, where $\vct s_a$ and $\vct s_b$ denote the single-reflection VSs of the two surfaces. The VS of this path is the image of $\vct s_a$ across surface $b$, i.e., the plane through $(\vct t+\vct s_b)/2$ with the normal $\vct n(\vct s_b)$, and its reflection matrix is given by $\vct R_k=\vct R(\vct s_b)\vct R(\vct s_a)$.

\emph{Equivalent VSs:} The image VSs cannot capture the diffracted and scattered paths or the reflected paths whose image sources are not identified from the measurements. To model these paths, we introduce equivalent VSs, each with a location $\vct s_k\in\Real^3$ and a fixed AoD $\vct e_k\in\Sphere$, $k=K+1,\ldots,K+N$. As shown in Fig.~\ref{fig:extension}(c), the AoA and the AoD of an equivalent VS are given by
\begin{equation}
 \vct u_k(\vct x)=\frac{\vct s_k-\vct x}{\|\vct s_k-\vct x\|},\qquad \vct d_k(\vct x)=\vct e_k,
 \label{eq:eqvsangles}
\end{equation}
i.e., the AoA follows from its location as for the image VSs, whereas the AoD does not change with the user location. Note that a path scattered once by a fixed point scatterer exactly follows this model with $\vct s_k$ at the scatterer and $\vct e_k$ pointing from the BS towards it, whereas a path diffracted by an edge follows it approximately. For the other paths, an equivalent VS reproduces the paired directions observed at the acquired voxels used to place it. The directional coefficient of an equivalent VS is defined in the same way as that of an image VS and is extended along its rays as an approximation.

By combining the two types of VSs, the double-directional APS in~\eqref{eq:aps} can be expressed as
\begin{equation}
 S(\vct x;\vct d,\vct u)=\sum_{k=0}^{K+N}\frac{\alpha_k(\vct x)}{\rho_k^2(\vct x)}\,\delta\big(\vct d-\vct d_k(\vct x)\big)\,\delta\big(\vct u-\vct u_k(\vct x)\big).
 \label{eq:model}
\end{equation}

\subsection{Problem Formulation}\label{sec:prob}
It is assumed that the BS location, the arrays and the beams at both ends, the voxels and the sample points, and the measured matrices are known, whereas the scene geometry, the material properties, the path phases, and the LoS states are unknown. Based on the VS model, the map is characterized by the geometries $\mathcal G=\{(\vct s_k,\vct R_k)\}_{k=1}^{K}\cup\{(\vct s_k,\vct e_k)\}_{k=K+1}^{K+N}$ of the VSs, the \emph{voxel coefficients} $\{\alpha_{rk}\}$, and an \emph{extension} $\mathcal E$. Specifically, $\alpha_{rk}\ge0$ denotes the directional coefficient of the BS ($k=0$) or VS $k$ at acquired voxel $r\in\calA$, which is approximated as a constant within the voxel, and $\mathcal E$ maps the voxel coefficients to the coefficients at every location in $\calX$. Let $\hat{\vct P}_i$ denote the beam-pair power matrix predicted by the map at voxel $i$. The prediction is evaluated by the \emph{beam-selection loss}, which is defined as the power loss of the beam pair selected from the prediction $\hat{\vct P}$ relative to the best beam pair of the reference $\vct P$, i.e.,
\begin{equation}
 \Lambda(\hat{\vct P},\vct P)=\min\Big\{10\log_{10}\frac{\max_{p,q}[\vct P]_{pq}}{[\vct P]_{\hat p\hat q}},\,\Lambda_{\max}\Big\},
 \label{eq:err}
\end{equation}
where $(\hat p,\hat q)=\arg\max_{p,q}[\hat{\vct P}]_{pq}$, and the cap $\Lambda_{\max}$ limits the loss at the voxels where a weak beam pair is selected. Ideally, the map should minimize the beam-selection loss over the set $\calU_+\subseteq\calU$ of the unacquired voxels with nonzero received power, i.e.,
\begin{equation}
\text{(P0)}\ \min_{K,\,N,\,\mathcal G,\,\{\alpha_{rk}\},\,\mathcal E}\ \sum_{i\in\calU_+}\Lambda\big(\hat{\vct P}_i,\bar{\vct P}_i\big).
\label{eq:prob0}
\end{equation}
However, (P0) cannot be directly solved, since no measurement is available at the unacquired voxels. To tackle this issue, we fit the map to the measured matrices of the acquired voxels, in which $\vct P_r$ is used in place of $\bar{\vct P}_r$. Since each reflection incurs an additional loss, the paths with more than two reflections are much weaker in general. Thus, only the image VSs with $J_k\in\{1,2\}$ reflections are considered, and the paths with more reflections are left to the equivalent VSs. For given numbers of VSs and given numbers of reflections of the image VSs, the geometries and the voxel coefficients are obtained by solving
\begin{align}
\text{(P1)}\ &\min_{\mathcal G,\,\{\alpha_{rk}\}}\ \sum_{r\in\calA}\frac{\big\|\vct P_r-\sum_{k=0}^{K+N}\alpha_{rk}\vct\Phi_{rk}\big\|_F^2}{\|\vct P_r\|_F^2}\label{eq:prob}\\
&\ \text{s.t.}\ \ \alpha_{rk}\ge0,\ \forall r\in\calA,\ \forall k,\quad \|\vct e_k\|=1,\ \forall k>K,\nonumber\\
&\ \phantom{\text{s.t.}}\ \ \vct R_k=\vct R(\vct s_k),\quad \forall k\le K\ \text{with}\ J_k=1,\nonumber\\
&\ \phantom{\text{s.t.}}\ \ \vct R_k\in\mathcal R_2,\quad \forall k\le K\ \text{with}\ J_k=2,\nonumber
\end{align}
where $\vct\Phi_{rk}$ denotes the beam-pair power matrix produced by VS $k$ at acquired voxel $r$ with a unit coefficient, which depends on the geometry of VS $k$, and $\mathcal R_2$ denotes the set of the products of two reflection matrices of the form $\vct I-2\vct n\vct n^\T$ with $\|\vct n\|=1$.

The above map construction is challenging due to the following four reasons. First, (P1) is nonconvex with many local optima in the geometries, since its objective depends on the VS locations through the beam patterns. Second, the beam sweep at a single voxel only resolves the directions to the beamwidths. Third, the numbers of VSs and their numbers of reflections are unknown, which results in a combinatorial search. Fourth, the visibility of a VS can change between the acquired voxels, so that the extension needs to infer where the VS is blocked.

\section{VS-Based Double-Directional Angular CKM}\label{sec:map}
In this section, we present the VS-based double-directional angular CKM for given VSs. Specifically, we express the beam-pair power matrix of each voxel by the unit responses of the VSs, and then propose a ray-guided extension method to predict the coefficient of each VS at unmeasured locations.

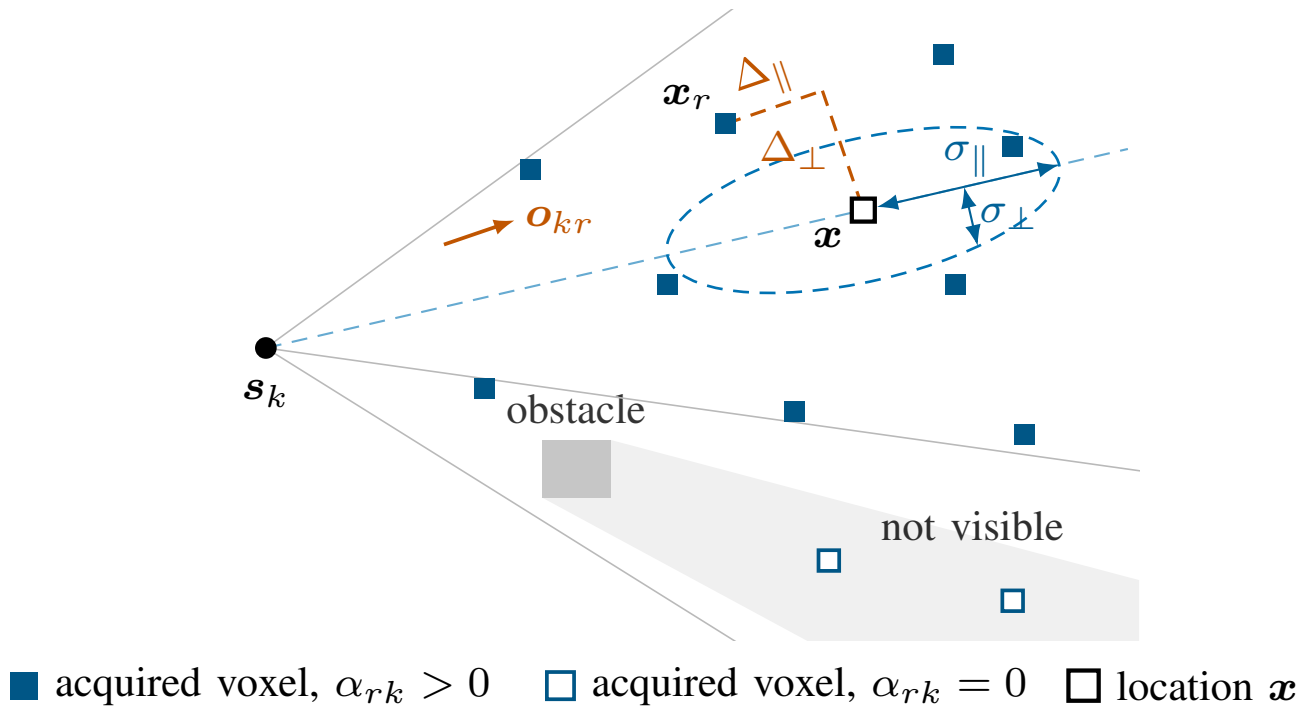
\begin{figure}[t]\centering
\begin{tikzpicture}[x=0.76cm,y=0.76cm,vsafig]
 \clip (-0.75,-2.55) rectangle (7.6,2.95);
 \coordinate (S) at (0,0); \coordinate (X) at (5.2,1.2); \coordinate (XR) at (4.0,1.95); \coordinate (P) at (4.844,2.239);
 \fill[gray!12] (2.4,-1.3)--(7.6,-4.11)--(7.6,-2.02)--(3.0,-0.8)--cycle;
 \fill[gray!45] (2.4,-1.3) rectangle (3.0,-0.8);
 \node[gray!40!black,anchor=south] at (2.7,-0.82) {obstacle};
 \foreach \ang in {-32,-8,36}{\draw[gray!55,line width=0.3pt] (S)--(\ang:7.9);}
 \draw[cblue!60,cons] (S)--(13:7.7);
 \draw[cblue,densely dashed,line width=0.5pt,rotate around={13:(X)}] (X) ellipse [x radius=1.75,y radius=0.62];
 \draw[<->,cblue!85!black,line width=0.4pt] ($(X)+(13:0.12)$)--($(X)+(13:1.75)$) node[pos=0.5,above,inner sep=1.5pt] {$\sigma_\parallel$};
 \draw[<->,cblue!85!black,line width=0.4pt] ($(X)+(13:0.9)+(-77:0.0)$)--($(X)+(13:0.9)+(-77:0.53)$) node[pos=0.5,right,inner sep=1.5pt] {$\sigma_\perp$};
 \draw[corange!90!black,line width=0.6pt,densely dashed] (XR)--(P) node[pos=0.5,above,sloped,inner sep=1.5pt] {$\Delta_\parallel$};
 \draw[corange!90!black,line width=0.6pt,densely dashed] (P)--(X) node[pos=0.5,left,inner sep=2pt] {$\Delta_\perp$};
 \draw[->,corange!90!black,line width=0.7pt] (1.55,0.9)--(2.17,1.112) node[pos=1,right,inner sep=1.5pt] {$\vct o_{kr}$};
 \node[gray!35!black] at (6.15,-1.55) {not visible};
 \foreach \px/\py in {3.5/0.55,6.5/1.75,6.0/0.55,2.3/1.55,1.9/-0.35,4.6/-0.55,6.6/-0.75,5.9/2.55}{\fill[cblue!75!black] ($(\px,\py)+(-0.09,-0.09)$) rectangle ++(0.18,0.18);}
 \fill[cblue!75!black] ($(XR)+(-0.09,-0.09)$) rectangle ++(0.18,0.18);
 \node[anchor=south east,inner sep=1.5pt] at ($(XR)+(-0.02,0.05)$) {$\vct x_r$};
 \foreach \px/\py in {4.9/-1.85,6.5/-2.2}{\draw[cblue!75!black,fill=white,line width=0.7pt] ($(\px,\py)+(-0.09,-0.09)$) rectangle ++(0.18,0.18);}
 \draw[query] ($(X)+(-0.1,-0.1)$) rectangle ++(0.2,0.2); \node[anchor=north east,inner sep=1.5pt] at ($(X)+(-0.1,-0.08)$) {$\vct x$};
 \node[imsrc] at (S) {}; \node[anchor=north] at ($(S)+(0,-0.12)$) {$\vct s_k$};
\end{tikzpicture}\\[2pt]
\begin{tikzpicture}[vsafig]
 \fill[cblue!75!black] (0,-0.09) rectangle ++(0.18,0.18); \node[anchor=west,inner sep=2pt] at (0.22,0) {acquired voxel, $\alpha_{rk}>0$};
 \draw[cblue!75!black,fill=white,line width=0.7pt] (3.55,-0.09) rectangle ++(0.18,0.18); \node[anchor=west,inner sep=2pt] at (3.77,0) {acquired voxel, $\alpha_{rk}=0$};
 \draw[query] (7.0,-0.1) rectangle ++(0.2,0.2); \node[anchor=west,inner sep=2pt] at (7.24,0) {location $\vct x$};
\end{tikzpicture}
\caption{An illustration of the ray-guided coefficient extension for VS $k$.}
\label{fig:rayext}
\end{figure}

\subsection{Unit Responses}\label{sec:map-unit}
To express the beam-pair power matrix of each voxel in terms of the VSs, we approximate the directional coefficient of each VS as a constant within the voxel. Let $\alpha_{ik}$ denote the coefficient of VS $k$ at voxel $i$. By substituting~\eqref{eq:model} into~\eqref{eq:pbar}, the beam-pair power matrix of voxel $i$ is modeled as $\bar{\vct P}_i=\sum_{k=0}^{K+N}\alpha_{ik}\vct\Phi_{ik}$, where
\begin{equation}
 \vct\Phi_{ik}=\frac1M\sum_{m=1}^M\frac{\vct g_{\rm r}\big(\vct u_k(\vct x_{im})\big)\vct g_{\rm t}^\T\big(\vct d_k(\vct x_{im})\big)}{\rho_k^2(\vct x_{im})}
 \label{eq:unitresp}
\end{equation}
is referred to as the \emph{unit response} of VS $k$ at voxel $i$.

\subsection{Ray-Guided Coefficient Extension}\label{sec:map-ext}
Fig.~\ref{fig:rayext} illustrates the extension of the coefficient of VS $k$ to a location $\vct x$. Due to the ray invariance, the acquired voxels close to the ray from $\vct s_k$ through $\vct x$ are the most informative about the coefficient at $\vct x$. To exploit this property, the separation between $\vct x$ and acquired voxel $r$ is decomposed into the components along and across the ray, i.e., $\Delta_{\parallel,kr}(\vct x)=\vct o_{kr}^\T(\vct x-\vct x_r)$ and $\Delta_{\perp,kr}^2(\vct x)=\|\vct x-\vct x_r\|^2-\Delta_{\parallel,kr}^2(\vct x)$, where $\vct o_{kr}=(\bar{\vct x}-\vct s_k)/\|\bar{\vct x}-\vct s_k\|$ denotes the direction of the ray from $\vct s_k$ through the midpoint $\bar{\vct x}=(\vct x+\vct x_r)/2$. The \emph{extension weight} of acquired voxel $r$ for VS $k$ is defined as
\begin{equation}
 \omega_{kr}(\vct x)=\frac{\exp\Big(-\frac{\Delta_{\perp,kr}^2(\vct x)}{2\sigma_\perp^2}-\frac{\Delta_{\parallel,kr}^2(\vct x)}{2\sigma_\parallel^2}\Big)}{\sum_{r'\in\calA}\exp\Big(-\frac{\Delta_{\perp,kr'}^2(\vct x)}{2\sigma_\perp^2}-\frac{\Delta_{\parallel,kr'}^2(\vct x)}{2\sigma_\parallel^2}\Big)},
 \label{eq:weight}
\end{equation}
where $\sigma_\parallel\ge\sigma_\perp>0$ denote the widths along and across the ray, respectively. As illustrated by the ellipse in Fig.~\ref{fig:rayext}, the weights concentrate on the acquired voxels in an elongated region along the ray. The voxel coefficients of a VS around $\vct x$ can be small under two different propagation conditions, i.e., the VS is blocked near $\vct x$, or the VS is visible around $\vct x$ while its fitted voxel coefficients fluctuate. Accordingly, we consider the following three rules to predict the coefficient at $\vct x$ based on the weights, i.e.,
\begin{align}
 \hat\alpha_k^{\rm log}(\vct x)&=\mu_k(\vct x)\exp\!\Big(\!\sum_{r\in\calA}\!\omega_{kr}(\vct x)\ln\max\{\alpha_{rk},\alpha_k^{\min}\}\!\Big)\!\!,\label{eq:extension}\\
 \hat\alpha_k^{\rm lin}(\vct x)&=\mu_k(\vct x)\sum_{r\in\calA}\omega_{kr}(\vct x)\,\alpha_{rk},\label{eq:extlin}\\
 \hat\alpha_k^{\rm vis}(\vct x)&=\mu_k(\vct x)\,v_k(\vct x)\,\frac{\sum_{r\in\calV_k}\omega_{kr}(\vct x)\,\alpha_{rk}}{\sum_{r\in\calV_k}\omega_{kr}(\vct x)},\label{eq:extvis}
\end{align}
which are referred to as the \emph{logarithmic rule}, the \emph{linear rule}~\cite{ren2026vsaps}, and the \emph{visibility rule}, respectively.

Specifically, the logarithmic rule in~\eqref{eq:extension} takes the weighted geometric mean of the voxel coefficients with the floor $\alpha_k^{\min}=\epsilon_{\min}\alpha_k^{\rm med}$, where $\alpha_k^{\rm med}$ denotes the median of the positive voxel coefficients of VS $k$, and $\epsilon_{\min}\ll1$ is a given constant. Moreover, $\hat\alpha_k^{\rm log}(\vct x)$ is set to zero if the geometric mean does not exceed $\alpha_k^{\min}$. Since a voxel coefficient close to zero lowers the geometric mean by orders of magnitude, the logarithmic rule suppresses the extension of the VS power into the region where the VS is not visible, e.g., the shaded region in Fig.~\ref{fig:rayext}, and is thus suitable when the VS is blocked near $\vct x$. In contrast, the linear rule in~\eqref{eq:extlin} takes the weighted arithmetic mean, which avoids the underestimation by the geometric mean and is thus suitable when the VS is visible around $\vct x$. The visibility rule in~\eqref{eq:extvis} estimates the visibility of the VS at each location from the voxel coefficients. Specifically, it applies the linear rule only over the set $\calV_k=\{r\in\calA:\alpha_{rk}\ge\epsilon_{\rm th}\alpha_k^{\rm med}\}$ of the acquired voxels from which VS $k$ is visible, where $\epsilon_{\rm th}<1$ is a given threshold, while the indicator
\begin{equation}
 v_k(\vct x)=\begin{cases}1,&\text{if }\dfrac{\sum_{r\in\calV_k}e^{-\|\vct x-\vct x_r\|^2/(2\sigma_\perp^2)}}{\sum_{r\in\calA}e^{-\|\vct x-\vct x_r\|^2/(2\sigma_\perp^2)}}\ge\dfrac12,\\[3pt]0,&\text{otherwise},\end{cases}
 \label{eq:visind}
\end{equation}
sets the coefficient to zero if these acquired voxels carry less than half of the weight around $\vct x$. In all three rules, $\mu_k(\vct x)$ denotes the \emph{mirror gate} in~\cite{ren2026vsaps}, which is given by
\begin{equation}
 \mu_k(\vct x)=\big(1+e^{-(\vct x-(\vct t+\vct s_k)/2)^\T\vct n(\vct s_k)/w_{\rm g}}\big)^{-1}
 \label{eq:gate}
\end{equation}
for a single-reflection VS with the transition width $w_{\rm g}>0$ and by $\mu_k(\vct x)=1$ otherwise. As such, $\mu_k(\vct x)$ suppresses the coefficient of a single-reflection VS behind its reflecting surface. If VS $k$ has no positive voxel coefficient, its extended coefficient is set to zero under all rules. Since the two conditions cannot be distinguished \emph{a priori}, one rule and the widths are selected for all VSs by minimizing the LOO loss in Section~\ref{sec:alg-sel}.

\subsection{Prediction and Storage}\label{sec:map-pred}
The beam-pair power matrix of an unacquired voxel $i\in\calU$ is predicted as
\begin{equation}
 \hat{\vct P}_i=\sum_{k=0}^{K+N}\hat\alpha_k(\vct x_i)\vct\Phi_{ik},
 \label{eq:predP}
\end{equation}
where $\hat\alpha_k(\vct x_i)$ is given by the selected rule. Since no sample points are measured at an unacquired voxel, its unit response $\vct\Phi_{ik}$ is computed by~\eqref{eq:unitresp} with the $M$ sample points replaced by $N_{\rm g}$ regular grid points $\{\vct x_{im}\}_{m=1}^{N_{\rm g}}$ in the voxel. Note that the prediction in~\eqref{eq:predP} is the beam-pair power matrix of the nonnegative double-directional APS
\begin{align}
 \hat S_i(\vct d,\vct u)={}&\frac1{N_{\rm g}}\sum_{m=1}^{N_{\rm g}}\sum_{k=0}^{K+N}\frac{\hat\alpha_k(\vct x_i)}{\rho_k^2(\vct x_{im})}\nonumber\\
 &\times\delta\big(\vct d-\vct d_k(\vct x_{im})\big)\,\delta\big(\vct u-\vct u_k(\vct x_{im})\big).
 \label{eq:predS}
\end{align}
As such, the map applies to other arrays by substituting their beam patterns into~\eqref{eq:unitresp}. Moreover, the map stores the geometries of the VSs, the centers of the acquired voxels, the voxel coefficients, and the selected extension, i.e., $\mathcal O\big(K+N+(K+N+1)|\calA|\big)$ values.

\section{Analysis of VS Localization and Direction Prediction}\label{sec:analysis}
In this section, we analyze the VS model to justify the VS representation and to provide guidelines for the algorithm design in Section~\ref{sec:alg}.

\subsection{VS Localization From Paired Directions}\label{sec:analysis-ident}
As illustrated in Fig.~\ref{fig:extension}(a), the departure ray from the BS and the arrival ray from the user of a single-reflection path intersect at the reflection point, which determines the lengths of the two segments of the path and thus the location of the VS on the arrival ray, as exploited in~\cite{shahmansoori2018position,mendrzik2019harnessing}.

\begin{proposition}\label{prop:ident}
Consider a path from the BS at $\vct t$ to the user at $\vct x$ via a single planar reflection with the AoD $\vct d$ and the AoA $\vct u$. Let $\vct v=\vct x-\vct t$, and let $\vartheta=\arccos(\vct d^\T\vct u)\in(0,\pi)$ denote the angle between the two segments of the path at the reflection point. Then, the distances from the reflection point to $\vct x$ and to $\vct t$ are given by
\begin{equation}
 \rho_{\rm x}=\frac{\cos\vartheta\,\vct d^\T\vct v-\vct u^\T\vct v}{\sin^2\vartheta},\quad \rho_{\rm t}=\frac{\vct d^\T\vct v-\cos\vartheta\,\vct u^\T\vct v}{\sin^2\vartheta},
 \label{eq:ab}
\end{equation}
respectively, and the VS is located at $\vct s=\vct x+\rho\,\vct u$, where $\rho=\rho_{\rm x}+\rho_{\rm t}$ denotes the distance from the user to the VS. For general nonparallel directions, \eqref{eq:ab} gives the closest points of the lines $\vct x+\rho_{\rm x}\vct u$ and $\vct t+\rho_{\rm t}\vct d$, which lie on the arrival ray and the departure ray if $\rho_{\rm x}>0$ and $\rho_{\rm t}>0$. Moreover, if $\vct u$ and $\vct d$ are perturbed in the plane of the path by small angles $\delta_{\rm u}$ and $\delta_{\rm d}$, respectively, $\rho$ and $\rho_{\rm x}$ change to the first order by at most
\begin{align}
 |\delta\rho|&\le\big(\rho_{\rm x}|\delta_{\rm u}|+\rho_{\rm t}|\delta_{\rm d}|\big)\cot(\vartheta/2),\label{eq:depthsens}\\
 |\delta\rho_{\rm x}|&\le\rho_{\rm x}|\cot\vartheta|\,|\delta_{\rm u}|+\rho_{\rm t}|\delta_{\rm d}|/\sin\vartheta.\label{eq:rhoxsens}
\end{align}
\end{proposition}
\begin{proof}
See Appendix~\ref{app:ident}.
\end{proof}

Proposition~\ref{prop:ident} shows that the paired directions observed at a single location are sufficient to locate a single-reflection VS. The above results provide two guidelines for the algorithm design. First, since the angle errors of a beam sweep are comparable to the beamwidths, \eqref{eq:depthsens} indicates a large uncertainty of the VS location obtained from a single acquired voxel. Therefore, the image VSs are located in Section~\ref{sec:alg-img} by matching each candidate location to the measurements at all acquired voxels jointly. Second, since~\eqref{eq:ab} gives the closest points of the two lines even if they do not intersect, it is used in Section~\ref{sec:alg-eq} to place each equivalent VS on its arrival ray, where $\rho_{\rm x}$ is replaced by a large distance for the nearly parallel rays according to~\eqref{eq:rhoxsens}, and the equivalent VSs placed at different voxels for the same path are then merged by intersecting their arrival lines.

\subsection{Direction Errors of Beam-Pair Reuse and VS Prediction}\label{sec:analysis-reuse}
The interpolation methods such as IDW and Kriging predict the power of a path at an unacquired voxel at the directions observed at the nearby acquired voxels, whereas the proposed map predicts the directions from the VS locations.

\begin{proposition}\label{prop:reuse}
Consider two locations $\vct x_r$ and $\vct x_i$ at which the path of VS $k\in\{0,1,\ldots,K\}$ is visible, and let $\bar\Delta_k$ denote the distance from $\vct x_i$ to the line through $\vct s_k$ and $\vct x_r$, i.e., the displacement of $\vct x_i$ across the ray through $\vct x_r$. Then, the AoD and the AoA of the path change between the two locations by the same angle $\varphi_k$, which is acute if $\|\vct x_i-\vct x_r\|<\max\{\rho_k(\vct x_r),\rho_k(\vct x_i)\}$ and satisfies
\begin{equation}
 \sin\varphi_k=\frac{\bar\Delta_k}{\rho_k(\vct x_i)}\le\frac{\|\vct x_i-\vct x_r\|}{\max\{\rho_k(\vct x_r),\rho_k(\vct x_i)\}}.
 \label{eq:reusebound}
\end{equation}
Moreover, if the VS location is perturbed by $\delta\vct s$ with $\|\delta\vct s\|<\rho_k(\vct x_i)$, the AoA predicted at $\vct x_i$ changes by an acute angle $\gamma_k$, which satisfies
\begin{equation}
 \sin\gamma_k\le\frac{\|\delta\vct s\|}{\rho_k(\vct x_i)}.
 \label{eq:vsbound}
\end{equation}
Furthermore, for a single-reflection VS with $\|\delta\vct s\|<\|\vct t-\vct s_k\|$, the predicted AoD changes by at most $\gamma_k+2\tilde\gamma_k$, where the acute angle $\tilde\gamma_k$ satisfies
\begin{equation}
 \sin\tilde\gamma_k\le\frac{\|\delta\vct s\|}{\|\vct t-\vct s_k\|}.
 \label{eq:aodbound}
\end{equation}
\end{proposition}
\begin{proof}
See Appendix~\ref{app:reuse}.
\end{proof}

Let $\theta\in(0,\pi/2)$ denote the tolerable direction error, e.g., half of the beamwidth. According to~\eqref{eq:reusebound}, $\varphi_k=0$ on the ray from $\vct s_k$ through $\vct x_r$, and thus, by the ray invariance, the power of the path at $\vct x_r$ determines that on the visible segment of this ray. However, the directions observed at $\vct x_r$ can be reused only if $\bar\Delta_k\le\rho_k(\vct x_i)\sin\theta$, i.e., within a displacement across the ray that is proportional to the path length and decreases for larger arrays with narrower beams. In contrast, \eqref{eq:vsbound} shows that the error of the AoA predicted by a VS is at most $\theta$ as long as $\|\delta\vct s\|\le\rho_k(\vct x_i)\sin\theta$, regardless of the distance between $\vct x_i$ and the acquired voxels. For a single-reflection VS, the perturbed reflection matrix rotates the predicted AoD by an additional angle of at most $2\tilde\gamma_k$ according to~\eqref{eq:aodbound}, so that its location needs to be accurate relative to the path length for the AoA and relative to $\|\vct t-\vct s_k\|$ for the AoD. For an equivalent VS, the AoD is fixed, and thus only its AoA follows the above results. Therefore, each path is represented by a VS with a location instead of the directions observed at the acquired voxels, and the tolerances in~\eqref{eq:vsbound} and~\eqref{eq:aodbound} allow locating the image VSs in Section~\ref{sec:alg-img} by a grid search followed by a local search.

\section{Proposed Map Construction Algorithm}\label{sec:alg}
In this section, we propose an algorithm to solve (P1) suboptimally and to select the number of equivalent VSs and the extension, which is summarized in Algorithm~\ref{alg:proposed}.

\subsection{Optimization of Voxel Coefficients}\label{sec:alg-nnls}
For given geometries $\mathcal G$, the unit responses $\{\vct\Phi_{rk}\}$ are fixed, and (P1) is decoupled into $|\calA|$ subproblems, each for one acquired voxel $r\in\calA$, i.e.,
\begin{equation}
\text{(P1.$r$)}\ \min_{\{\alpha_{rk}\ge0\}_k}\ \Big\|\vct P_r-\sum_{k}\alpha_{rk}\vct\Phi_{rk}\Big\|_F^2,
\label{eq:nnls}
\end{equation}
where $k$ runs over the BS and the VSs in $\mathcal G$. Problem (P1.$r$) is a convex nonnegative least-squares (NNLS) problem, which is optimally solved by the active-set method in~\cite{lawson1995nnls}. With the obtained solution $\{\alpha_{rk}^\star(\mathcal G)\}$, (P1) reduces to the minimization of
\begin{equation}
 F(\mathcal G)=\sum_{r\in\calA}\frac{\big\|\vct P_r-\sum_{k}\alpha_{rk}^\star(\mathcal G)\vct\Phi_{rk}\big\|_F^2}{\|\vct P_r\|_F^2}
 \label{eq:fitobj}
\end{equation}
over the geometries only, and the measured power at voxel $r$ that is not captured by the BS and the VSs in $\mathcal G$ is given by the \emph{residual matrix} $\vct Y_r(\mathcal G)=\big[\vct P_r-\sum_{k}\alpha_{rk}^\star(\mathcal G)\vct\Phi_{rk}\big]_+$, where $[\cdot]_+$ sets the negative entries to zero.

\subsection{Localization of Image VSs}\label{sec:alg-img}
Since the minimization of $F(\mathcal G)$ over the image VSs is nonconvex with an unknown number $K$, the image VSs are added to $\mathcal G$ one at a time, where $\mathcal G_\tau$ denotes the set of geometries after iteration $\tau$ with $\mathcal G_0=\emptyset$. Each candidate geometry $(\vct s,\vct R)$ in iteration $\tau$ is evaluated at all acquired voxels jointly. Let $\vct u_r(\vct s)=(\vct s-\vct x_r)/\|\vct s-\vct x_r\|$ denote the AoA of the candidate at $\vct x_r$, and let $\vct\Upsilon(\vct d,\vct u)=\vct g_{\rm r}(\vct u)\vct g_{\rm t}^\T(\vct d)$ denote the beam-pair power matrix of a path with the directions $(\vct d,\vct u)$ and a unit power. Then, the \emph{imaging function} is defined as
\begin{equation}
 \Gamma_\tau(\vct s,\vct R)=\sum_{r\in\calA}\!\iota_r(\vct s,\vct R)\frac{\big[\big\langle\vct\Psi_r(\vct s,\vct R),\vct Y_r(\mathcal G_{\tau-1})\big\rangle_F\big]_+^2}{\|\vct P_r\|_F^2},
 \label{eq:image}
\end{equation}
where
\begin{equation}
 \vct\Psi_r(\vct s,\vct R)=\frac{\vct\Upsilon\big(-\vct R^\T\vct u_r(\vct s),\vct u_r(\vct s)\big)}{\big\|\vct\Upsilon\big(-\vct R^\T\vct u_r(\vct s),\vct u_r(\vct s)\big)\big\|_F}
 \label{eq:atom}
\end{equation}
denotes the normalized response of the candidate at the center of voxel $r$, which is set to zero if the denominator is zero. Moreover, $\iota_r(\vct s,\vct R)=1$ if the AoD $-\vct R^\T\vct u_r(\vct s)$ lies in the angular sector covered by the BS array, and $\iota_r(\vct s,\vct R)=0$ otherwise. For a single-reflection VS, $\iota_r(\vct s,\vct R)=1$ additionally requires $(\vct x_r-(\vct t+\vct s)/2)^\T\vct n(\vct s)>0$, i.e., $\vct x_r$ and $\vct t$ lie on the same side of the reflecting surface. Since $\min_{a\ge0}\|\vct Y-a\vct\Psi\|_F^2=\|\vct Y\|_F^2-[\langle\vct\Psi,\vct Y\rangle_F]_+^2$ holds for any $\vct Y$ and any $\vct\Psi$ with $\|\vct\Psi\|_F=1$, each term in~\eqref{eq:image} approximates the decrease of the corresponding term in~\eqref{eq:fitobj} when the candidate is added to $\mathcal G_{\tau-1}$, where the other coefficients are fixed and the negative entries of the residual are neglected.

The candidate set $\mathcal S_\tau$ in iteration $\tau$ consists of a single-reflection candidate and a set of double-reflection candidates. For the former, $\Gamma_\tau(\vct s,\vct R(\vct s))$ is first evaluated on a grid with step $\Delta_{\rm g}$ over a given search region $\mathcal Z\subset\Real^3$, where the peaks within a distance $d_0$ of the BS or the initial points of the previous iterations are discarded. If a peak is retained, the candidate is obtained by locally maximizing $\Gamma_\tau(\vct s,\vct R(\vct s))$ over $\vct s$ via the derivative-free Nelder--Mead simplex method~\cite{nelder1965simplex} initialized at the strongest retained peak, and no single-reflection candidate is generated otherwise. The double-reflection candidates are the images of $\vct s_a$ across the reflecting surface of $\vct s_b$ for all ordered pairs $(a,b)$ of the single-reflection VSs in $\mathcal G_{\tau-1}$ with $a\neq b$, i.e.,
\begin{equation}
 \vct s_{ab}=\vct s_a-2\vct n(\vct s_b)\vct n^\T(\vct s_b)\big(\vct s_a-\tfrac12(\vct t+\vct s_b)\big)
 \label{eq:double}
\end{equation}
and $\vct R_{ab}=\vct R(\vct s_b)\vct R(\vct s_a)$, where the candidates within a distance $d_1$ of the BS or a VS in $\mathcal G_{\tau-1}$ are excluded. For a nonempty $\mathcal S_\tau$, the best candidate in iteration $\tau$ is obtained by solving
\begin{equation}
 \text{(P2)}\ \max_{(\vct s,\vct R)\in\mathcal S_\tau}\ \Gamma_\tau(\vct s,\vct R)
 \label{eq:greedy}
\end{equation}
via enumeration, whose optimal solution is denoted by $(\vct s_\tau,\vct R_\tau)$. If $\Gamma_\tau(\vct s_\tau,\vct R_\tau)\ge\Gamma_{\rm th}$, the VS is added, i.e., $\mathcal G_\tau=\mathcal G_{\tau-1}\cup\{(\vct s_\tau,\vct R_\tau)\}$, and the residual matrices are updated by solving (P1.$r$) for all $r\in\calA$, where $\Gamma_{\rm th}$ denotes a given threshold on the approximate decrease of $F(\mathcal G)$. The iterations stop with $K$ image VSs if $\mathcal S_\tau$ is empty, $\Gamma_\tau(\vct s_\tau,\vct R_\tau)<\Gamma_{\rm th}$, or the maximum number $N_{\rm img}$ of image VSs has been reached.

Finally, with $\mathcal G=\mathcal G_K$, the locations of the $K$ image VSs are refined once in turn by solving
\begin{equation}
 \text{(P3)}\ \min_{\vct s\in\Real^3}\ F\big(\mathcal G^{(k)}(\vct s)\big),\quad k=1,\ldots,K,
 \label{eq:refine}
\end{equation}
where $\mathcal G^{(k)}(\vct s)$ denotes the current $\mathcal G$ with the geometry of VS $k$ replaced by $(\vct s,\vct R(\vct s))$ if $J_k=1$ and by $(\vct s,\vct R_k)$ if $J_k=2$. Since (P3) is nonconvex, it is solved locally by the Nelder--Mead method~\cite{nelder1965simplex} starting from the current location of VS $k$.

\subsection{Generation of Candidate Equivalent VSs}\label{sec:alg-eq}
The equivalent VSs are generated from the measured power that the BS and the image VSs fail to predict. Since the map predicts the beam-pair powers from the extended coefficients instead of the fitted ones, this power is given by the \emph{extended residual matrix}
\begin{equation}
 \tilde{\vct Y}_r=\Big[\vct P_r-\sum_{k=0}^{K}\hat\alpha_k(\vct x_r;\mathcal E_0)\vct\Phi_{rk}\Big]_+,
 \label{eq:resloc}
\end{equation}
where $\hat\alpha_k(\vct x_r;\mathcal E_0)$ denotes the coefficient of the BS or VS $k$ extended to $\vct x_r$ from all acquired voxels by a preliminary extension $\mathcal E_0$, which is selected from the three rules and the given widths in Section~\ref{sec:map-ext} by validation on held-out acquired voxels.

\subsubsection{Extraction of Paired Directions}
The paired directions of the residual power at each acquired voxel $r$ are extracted by solving
\begin{equation}
 \text{(P4)}\ \min_{\{\eta_{n}\ge0,\,\bar{\vct d}_{n},\,\bar{\vct u}_{n}\in\Sphere\}}\ \Big\|\tilde{\vct Y}_r-\sum_{n=1}^{N_{\rm a}}\eta_{n}\,\vct\Upsilon(\bar{\vct d}_{n},\bar{\vct u}_{n})\Big\|_F^2,
 \label{eq:atomfit}
\end{equation}
where $N_{\rm a}$ and $\eta_n$ denote the maximum number of pairs and the power of the $n$-th pair, respectively. Since (P4) is nonconvex in the directions, it is solved approximately by adding one pair at a time, where each new pair is initialized at the steering directions of the beam pair with the largest entry of the remainder $\tilde{\vct Y}_r-\sum_{n}\eta_n\vct\Upsilon(\bar{\vct d}_n,\bar{\vct u}_n)$, and the directions and the powers of all added pairs are then updated by the Nelder--Mead method~\cite{nelder1965simplex} and NNLS, respectively. The extraction stops when $N_{\rm a}$ pairs have been added or the largest entry of the remainder falls below a fraction $\epsilon_{\rm a}$ of that of $\tilde{\vct Y}_r$.

\subsubsection{Placement}
For each extracted pair $(\bar{\vct d},\bar{\vct u})$ at voxel $r$, an equivalent VS with the AoD $\vct e=\bar{\vct d}$ is placed on the arrival ray at $\vct s=\vct x_r+\rho_{\rm e}\bar{\vct u}$, where $\rho_{\rm e}=\rho_{\rm x}$ if
\begin{align}
 &\sin\bar\vartheta\ge\epsilon_{\rm p},\quad D\le\rho_{\rm x}\le2L_{\rm b},\quad\rho_{\rm t}>0,\nonumber\\
 &\|\vct x_r+\rho_{\rm x}\bar{\vct u}-\vct t-\rho_{\rm t}\bar{\vct d}\|\le L_{\rm b},
 \label{eq:valid}
\end{align}
and $\rho_{\rm e}=2L_{\rm b}$ otherwise. In~\eqref{eq:valid}, $\rho_{\rm x}$ and $\rho_{\rm t}$ are given by~\eqref{eq:ab} with $\vct d=\bar{\vct d}$, $\vct u=\bar{\vct u}$, and $\vct x=\vct x_r$, $\bar\vartheta=\arccos(\bar{\vct d}^\T\bar{\vct u})$ denotes the angle between the two lines, $\epsilon_{\rm p}$ denotes a given threshold, and $L_{\rm b}$ denotes the diagonal length of the bounding box of the voxel centers and the BS. The conditions in~\eqref{eq:valid} exclude the nearly parallel lines, for which $\rho_{\rm x}$ is inaccurate according to~\eqref{eq:rhoxsens}, and the closest points beyond the scale of the scene, in which case the equivalent VS acts as a distant source that reproduces the paired directions observed at voxel $r$.

\subsubsection{Merging}
Since the equivalent VSs placed at different acquired voxels may correspond to the same path, they are merged in descending order of their powers. Let $\vct s_j$, $\vct e_j$, $\eta_j$, $\bar{\vct u}_j$, and $r_j$ denote the location, the AoD, the power, the extracted AoA, and the acquired voxel of the $j$-th placed VS, respectively. For the strongest unmerged VS $j$, the group $\mathcal M_j$ consists of VS $j$ and the unmerged VSs $j'$ that satisfy
\begin{align}
 &\|\vct s_{j'}-\vct s_j\|\le d_{\rm m},\quad r_{j'}\neq r_j,\nonumber\\
 &\arccos(\vct e_{j'}^\T\vct e_j)<\min\{\theta_{\rm t}(\vct e_j),\theta_{\rm t}(\vct e_{j'})\},
 \label{eq:group}
\end{align}
where $d_{\rm m}$ denotes the merging distance, and $\theta_{\rm t}(\vct e)$ denotes the half-power beamwidth of the BS array steered to the direction $\vct e$. If several VSs from the same acquired voxel satisfy~\eqref{eq:group}, only the strongest one is included. Then, the VSs in $\mathcal M_j$ are replaced by one equivalent VS with
\begin{align}
 \vct e&=\frac{\sum_{j'\in\mathcal M_j}\eta_{j'}\vct e_{j'}}{\big\|\sum_{j'\in\mathcal M_j}\eta_{j'}\vct e_{j'}\big\|},\label{eq:mergee}\\
 \vct s&=\Big(\sum_{j'\in\mathcal M_j}\eta_{j'}\vct\Pi_{j'}\Big)^{-1}\sum_{j'\in\mathcal M_j}\eta_{j'}\vct\Pi_{j'}\vct x_{r_{j'}},\label{eq:merges}
\end{align}
where $\vct\Pi_j=\vct I-\bar{\vct u}_j\bar{\vct u}_j^\T$, and the location in~\eqref{eq:merges} is the point closest to the arrival lines of the group in the weighted least-squares sense. If the matrix inverted in~\eqref{eq:merges} is singular or ill-conditioned, or if the location in~\eqref{eq:merges} is less than $D$ ahead of an acquired voxel of the group along its arrival ray, the power-weighted mean of the locations in $\mathcal M_j$ is adopted instead. The merging yields $N_{\rm c}$ candidate equivalent VSs, which are indexed by $c=1,\ldots,N_{\rm c}$.

\subsection{Selection of Equivalent VSs and Extension}\label{sec:alg-sel}
Since the loss in (P0) cannot be evaluated at the unacquired voxels, the number of equivalent VSs and the extension are selected by minimizing the LOO loss over the acquired voxels. In the LOO loss, the image VSs and the candidates are estimated once from all acquired voxels and are not re-estimated for each predicted voxel. Let $\mathcal F\subset[0,1]$ denote the set of candidate fractions of the retained equivalent VSs, and let $\mathfrak E$ denote the set of candidate extensions, each of which is specified by one of the three rules in Section~\ref{sec:map-ext} and the widths $\sigma_\perp\le\sigma_\parallel$ from given grids.

Each acquired voxel $r\in\calA$ is predicted from the other acquired voxels as follows. First, the candidates formed only from voxel $r$ are removed, and (P1.$r'$) is solved for all $r'\in\calA\setminus\{r\}$ with the BS, the image VSs, and the remaining $N_{\rm c}^{(-r)}$ candidates. Then, the candidates are ranked in descending order of their total beam-pair powers at the other acquired voxels, i.e.,
\begin{equation}
 \tilde\eta_c^{(-r)}=\sum_{r'\in\calA\setminus\{r\}}\alpha_{r'c}\,\vct 1^\T\vct\Phi_{r'c}\vct 1,
 \label{eq:rank}
\end{equation}
where $\alpha_{r'c}$ and $\vct\Phi_{r'c}$ denote the obtained voxel coefficient and the unit response of candidate $c$ at voxel $r'$, respectively, and $\vct 1$ denotes the all-one vector of a proper dimension. Next, for each pair $(f,\mathcal E)$, the first $\lceil fN_{\rm c}^{(-r)}\rceil$ candidates are retained, and the voxel coefficients are refitted by solving (P1.$r'$) for all $r'\in\calA\setminus\{r\}$ and are extended to $\vct x_r$ by $\mathcal E$, which gives the prediction $\hat{\vct P}_r^{(-r)}(f,\mathcal E)=\sum_{k}\hat\alpha_k^{(-r)}(\vct x_r;f,\mathcal E)\vct\Phi_{rk}$ with $k$ running over the BS, the image VSs, and the retained candidates.

Accordingly, the LOO loss is defined as
\begin{equation}
 \mathcal L_{\rm LOO}(f,\mathcal E)=\sum_{\calA'\in\{\calA_{\rm L},\calA_{\rm N}\}}\,\sum_{r\in\calA'}\frac{\Lambda\big(\hat{\vct P}_r^{(-r)}(f,\mathcal E),\vct P_r\big)}{2|\calA'|},
 \label{eq:loosel}
\end{equation}
where $\calA_{\rm L}=\calA_{\rm L}(f,\mathcal E)$ denotes the set of the acquired voxels at which the predicted power of the selected beam pair is positive and the BS contributes at least half of it, i.e., the LoS path dominates the prediction, and $\calA_{\rm N}=\calA\setminus\calA_{\rm L}$. The two sets are equally weighted to prevent the loss from being dominated by the larger one, whereas the average over all acquired voxels is adopted if either set contains fewer than a given number $N_{\min}$ of voxels. Finally, the fraction and the extension are selected by solving
\begin{equation}
 \text{(P5)}\ \min_{f\in\mathcal F,\,\mathcal E\in\mathfrak E}\ \mathcal L_{\rm LOO}(f,\mathcal E)
 \label{eq:select}
\end{equation}
via enumeration, where the ties are broken in favor of fewer equivalent VSs.

\begin{algorithm}[t]
\caption{Proposed Map Construction Algorithm}\label{alg:proposed}
\footnotesize
\renewcommand{\algorithmicrequire}{\textbf{Input:}}\renewcommand{\algorithmicensure}{\textbf{Output:}}
\begin{algorithmic}[1]
\REQUIRE $\{\vct P_r\}_{r\in\calA}$, $\vct t$, voxel centers, sample points, beam patterns, $\mathcal Z$, $\Gamma_{\rm th}$, $N_{\rm img}$, $N_{\rm a}$, $d_{\rm m}$, $\mathcal F$, and $\mathfrak E$.
\ENSURE $\mathcal G$, $\{\alpha_{rk}\}$, and $\mathcal E^\star$.
\item[] \hspace{-\algorithmicindent}\textbf{Step 1:} Localization of image VSs
\STATE Initialize $\mathcal G_0=\emptyset$ and $\tau=1$, and solve (P1.$r$) for all $r\in\calA$.
\WHILE{$\tau\le N_{\rm img}$}
\STATE Construct the candidate set $\mathcal S_\tau$. \textbf{if} $\mathcal S_\tau=\emptyset$ \textbf{then} break.
\STATE Obtain $(\vct s_\tau,\vct R_\tau)$ by solving (P2). \textbf{if} $\Gamma_\tau(\vct s_\tau,\vct R_\tau)<\Gamma_{\rm th}$ \textbf{then} break.
\STATE Set $\mathcal G_\tau=\mathcal G_{\tau-1}\cup\{(\vct s_\tau,\vct R_\tau)\}$, solve (P1.$r$) for all $r\in\calA$, and set $\tau\leftarrow\tau+1$.
\ENDWHILE
\STATE Set $K=\tau-1$ and $\mathcal G=\mathcal G_K$, refine the locations of the image VSs by solving (P3) for $k=1,\ldots,K$, and solve (P1.$r$) for all $r\in\calA$.
\item[] \hspace{-\algorithmicindent}\textbf{Step 2:} Generation of candidate equivalent VSs
\STATE Select $\mathcal E_0$ and compute $\{\tilde{\vct Y}_r\}$ by~\eqref{eq:resloc}.
\STATE Solve (P4) approximately and place an equivalent VS for each extracted pair with $\rho_{\rm e}$ determined by~\eqref{eq:valid}, for all $r\in\calA$.
\STATE Group the equivalent VSs by~\eqref{eq:group} and merge them by~\eqref{eq:mergee} and~\eqref{eq:merges}, which yields $N_{\rm c}$ candidates.
\item[] \hspace{-\algorithmicindent}\textbf{Step 3:} Selection of equivalent VSs and extension
\STATE Obtain $(f^\star,\mathcal E^\star)$ by solving (P5).
\STATE Solve (P1.$r$) for all $r\in\calA$ with the BS, the image VSs, and all candidates, rank the candidates by~\eqref{eq:rank} over $\calA$, add the first $N=\lceil f^\star N_{\rm c}\rceil$ candidates to $\mathcal G$, and solve (P1.$r$) for all $r\in\calA$.
\end{algorithmic}
\end{algorithm}

In Step 1 of Algorithm~\ref{alg:proposed}, $\vct Y_r(\mathcal G_{\tau-1})$ in~\eqref{eq:image} is replaced by its best rank-$n_{\rm s}$ approximation, so that evaluating~\eqref{eq:image} at $N_{\rm z}$ grid points requires $\mathcal O(N_{\rm z}|\calA|n_{\rm s})$ operations after the singular vectors of the residual matrices are projected onto the tabulated beam patterns. In Step 3, evaluating the LOO loss requires solving $\mathcal O(|\mathcal F||\calA|^2)$ NNLS problems with at most $K+N_{\rm c}+1$ variables.

\section{Simulation Results}\label{sec:sim}
In this section, simulation results are presented to evaluate the proposed map in an indoor office and an outdoor campus. We first compare it with the benchmark schemes under different acquisition ratios and distances to the acquired voxels, and then evaluate the contribution of each type of VS and the performance for other arrays.

\subsection{Simulation Setup}\label{sec:sim-setup}
\begin{figure}[t]\centering
\includegraphics[width=\columnwidth,trim=0 5 0 8,clip]{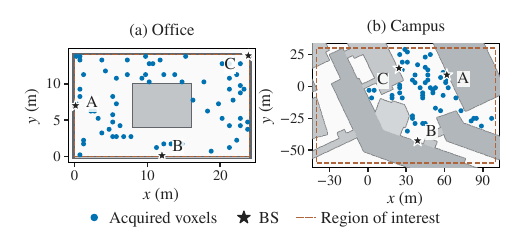}
\caption{Simulation scenes with the BS locations and one acquisition pattern of site A at $\beta=5\%$. (a) Office. (b) Campus.}
\label{fig:scenes}
\end{figure}

\begin{table}[t]\centering
\caption{Performance Comparison at $\beta=5\%$ for the Sweep Arrays}\label{tab:main}
\begin{tabular}{@{}l@{\hspace{4pt}}c@{\hspace{4pt}}c@{\hspace{4pt}}c@{\hspace{4pt}}c@{\hspace{4pt}}c@{\hspace{4pt}}r@{}}
\toprule
Method & \shortstack{Loss\\(dB)} & \shortstack{Loss at distant\\voxels (dB)} & \shortstack{Hit rate\\(\%)} & \shortstack{Spectrum\\similarity} & \shortstack{Median\\spectrum error} & \shortstack{Stored\\values} \\
\midrule
Proposed & \textbf{1.05} & \textbf{3.85} & \textbf{90.0} & \textbf{0.938} & \textbf{0.0362} & \textbf{7,027} \\
Log-IDW & 3.23 & 11.28 & 63.2 & 0.801 & 0.3224 & 234,423 \\
Kriging & 3.15 & 13.43 & 67.0 & 0.815 & 0.4670 & 238,182 \\
Separable & 4.86 & 14.03 & 56.2 & 0.737 & 0.3368 & 9,516 \\
NF & 3.96 & 14.00 & 50.5 & 0.754 & 0.5451 & 100,515 \\
\bottomrule
\end{tabular}

\end{table}

As shown in Fig.~\ref{fig:scenes}, we consider two simulation scenes, i.e., an indoor office and the outdoor NUS campus. The office is an indoor floor of $24\times14\times3$~m$^3$ with a central concrete core, where three wall-mounted access points at a height of $2.2$~m serve as the BSs, and the voxels lie at the user height of $1.2$~m with $D=0.5$~m and $M=8$. The campus is an outdoor area of $140\times90$~m$^2$ with the building footprints mostly taken from OpenStreetMap~\cite{osm}, where three BSs are placed at a height of $12$~m, and the voxels lie at the user height of $1.5$~m with $D=2$~m and $M=16$. Each BS location is referred to as a \emph{site}, and the three sites of each scene are labeled as A, B, and C. The paths are computed by Sionna RT~\cite{hoydis2023sionna} at $28$~GHz with the ITU concrete and plasterboard materials, up to $3$ interactions per path including the specular reflections and the edge diffractions. The beam sweeps are noise-free, and the sample points and the array orientations are known. In both scenes, the sample points are drawn uniformly in horizontal squares of side $D$ at the user height.

\begin{figure}[t]\centering
\includegraphics[width=\columnwidth]{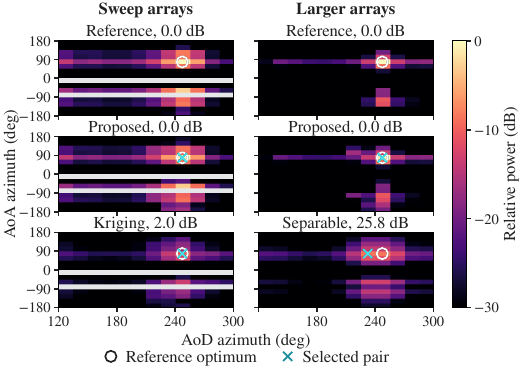}
\caption{Maximum beam-pair powers over the azimuth bins of the AoD and the AoA at a campus test voxel for the sweep arrays and the larger arrays, in dB relative to the reference peak of each column.}
\label{fig:aps}
\end{figure}

\begin{figure}[t]\centering
\includegraphics[width=\columnwidth]{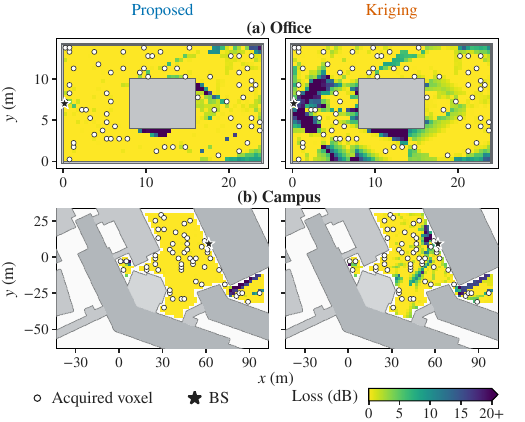}
\caption{Beam-selection loss over the test voxels at site A with $\beta=5\%$ for the proposed map and Kriging. (a) Office. (b) Campus.}
\label{fig:spatial}
\end{figure}

The BS is equipped with an $8\times8$ uniform planar array with half-wavelength spacing and cosine element patterns, whose $Q_{\rm t}=120$ beams are steered to a twice-oversampled grid of direction cosines from below the BS up to just above the horizon. The user is equipped with a lattice array of $4\times4\times2$ isotropic elements along the two horizontal axes and the vertical axis with half-wavelength spacing, whose $Q_{\rm r}=32$ beams point to $16$ azimuths at each of the elevations $\pm20^\circ$. These arrays are referred to as the \emph{sweep arrays}. To evaluate the map for other arrays, we also consider a $16\times16$ BS array with $470$ beams and an $8\times8\times2$ user array with $64$ beams, which adopt the same element patterns and are referred to as the \emph{larger arrays}.

For a given acquisition ratio $\beta$, the acquired voxels are drawn uniformly at random from the voxels whose channel gain exceeds $-160$~dB. For each site and each $\beta\in\{2\%,5\%,10\%\}$, three sets of acquired voxels are drawn, which are referred to as \emph{acquisition patterns} and are nested over the ratios. The measured matrices are computed by~\eqref{eq:sweep} and thus include the cross terms, whereas the reference at an unacquired voxel is $\bar{\vct P}_i$ in~\eqref{eq:pbar}.

In Algorithm~\ref{alg:proposed}, we set $N_{\rm img}=14$, $\Gamma_{\rm th}=0.03$, $N_{\rm a}=8$, $d_{\rm m}=2D$, and $\mathcal F=\{0,\frac14,\frac12,1\}$, while $\mathfrak E$ consists of the three rules with $\sigma_\perp\in\{0.75,1.5,3\}D$ and $\sigma_\parallel\in\{3,6,12,24\}D$. The same settings of Algorithm~\ref{alg:proposed} are adopted for all scenes, sites, and acquisition ratios. Moreover, the search region $\mathcal Z$ extends the bounding box of the BS and the voxel centers horizontally by $1.2$ times its horizontal diagonal on each side. Note that the two scenes were used for both the development and the evaluation of the algorithm, where the candidate fraction $f=0$ was added after examining the ablation at $\beta=5\%$ on the evaluation patterns, which changes the mean loss by at most 0.06~dB.

\subsection{Benchmark Schemes and Performance Metrics}\label{sec:sim-metrics}
For performance comparison, we consider the following four benchmark schemes, which are based on the same measured matrices as the proposed map.
\begin{itemize}
\item \emph{Log-IDW:} The beam-pair power matrix is predicted as the average of the measured matrices of the four nearest acquired voxels in dB with inverse-square-distance weights.
\item \emph{Kriging:} Each beam-pair power is predicted in dB by the ordinary Kriging method in~\cite{romero2022radiomap} with an exponential covariance function, whose range and nugget are selected on $20\%$ of the acquired voxels.
\item \emph{Separable interpolation (Separable):} The row and column sums of the measured matrices, i.e., the beam powers at the user and at the BS, and the total power are interpolated in linear power with the weights of Log-IDW, and the matrix is predicted as their outer product divided by the total power. For the larger arrays, the power of each measured beam is spread over the new beams in proportion to their gains in the steering direction of the measured beam.
\item \emph{NF:} A multilayer perceptron with two hidden layers of $128$ units takes the horizontal coordinates of the voxel center encoded by the sines and cosines of $64$ random frequency vectors and predicts at most $16$ principal components of the measured matrices in dB. It is trained for each site and acquisition pattern, with the frequency scale selected on a validation set of $20\%$ of the acquired voxels.
\end{itemize}
Note that separable interpolation predicts the beam powers at each end, which can be remapped to the beams of the larger arrays. Thus, only separable interpolation is considered for the larger arrays. Moreover, the benchmark schemes do not exploit the BS location, whereas all variants of the proposed map in Section~\ref{sec:sim-abl} include its BS term.

The \emph{test voxels} are the unacquired voxels with a channel gain above $-160$~dB whose best reference beam pair for the target arrays has a gain above $-140$~dB. The test voxels farther than $5D$ from every acquired voxel are referred to as the \emph{distant voxels}. The performance is evaluated at the test voxels by the following four metrics.
\begin{itemize}
\item \emph{Beam-selection loss:} The loss $\Lambda_i=\Lambda(\hat{\vct P}_i,\bar{\vct P}_i)$ in~\eqref{eq:err} is evaluated with $\Lambda_{\max}=40$~dB.
\item \emph{Hit rate:} The hit rate is the fraction of the test voxels with $\Lambda_i\le1$~dB.
\item \emph{Spectrum similarity:} The spectrum similarity is defined as $\zeta_i=\langle\hat{\vct P}_i,\bar{\vct P}_i\rangle_F/(\|\hat{\vct P}_i\|_F\|\bar{\vct P}_i\|_F)\in[0,1]$, where $\zeta_i=0$ for an all-zero prediction.
\item \emph{Spectrum error:} The spectrum error is defined as $\epsilon_i=\|\hat{\vct P}_i-\bar{\vct P}_i\|_F^2/\|\bar{\vct P}_i\|_F^2$, whose median within each acquisition pattern is reported since $\epsilon_i$ is very large at a few voxels with a weak reference.
\end{itemize}
All metrics are computed over the test voxels of each acquisition pattern, averaged over the acquisition patterns of each scene, and then averaged over the two scenes, where the 95\% confidence intervals (CIs) are obtained by $4000$ bootstrap resamples of the sites and of the acquisition patterns of each site within each scene.%

\begin{figure}[t]\centering
\includegraphics[width=\columnwidth,trim=0 5 0 3,clip]{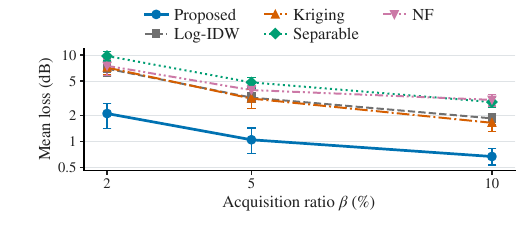}
\caption{Mean beam-selection loss versus the acquisition ratio $\beta$ for the sweep arrays with the 95\% CIs.}
\label{fig:ratio}
\end{figure}

\begin{figure}[t]\centering
\includegraphics[width=\columnwidth,trim=0 5 0 3,clip]{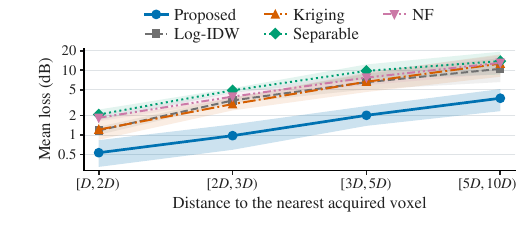}
\caption{Mean beam-selection loss versus the distance from the test voxel to the nearest acquired voxel at $\beta=5\%$ for the sweep arrays with the 95\% CIs.}
\label{fig:dist}
\end{figure}

\begin{figure}[t]\centering
\includegraphics[width=\columnwidth]{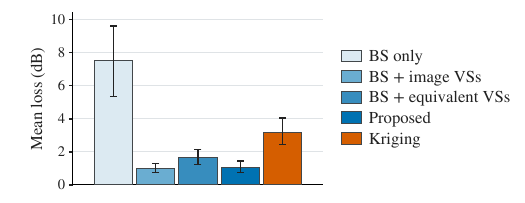}
\caption{Mean beam-selection loss of the proposed map, its variants, and Kriging at $\beta=5\%$ for the sweep arrays with the 95\% CIs.}
\label{fig:ablation}
\end{figure}

\begin{figure}[t]\centering
\includegraphics[width=\columnwidth]{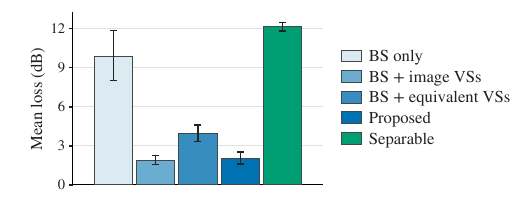}
\caption{Mean beam-selection loss of the proposed map, its variants, and separable interpolation at $\beta=5\%$ for the larger arrays with the 95\% CIs.}
\label{fig:arrays}
\end{figure}

\subsection{Overall Performance}\label{sec:sim-overall}
Table~\ref{tab:main} compares the proposed map with the benchmark schemes at $\beta=5\%$ for the sweep arrays in terms of the mean beam-selection loss over all test voxels and over the distant voxels, the hit rate, the spectrum similarity, the median spectrum error, and the number of stored values. It is observed that the proposed map achieves the best performance in all metrics. In particular, it reduces the mean beam-selection loss of Kriging, i.e., the best benchmark scheme, from 3.15~dB to 1.05~dB. The loss is reduced from 3.33~dB to 1.06~dB in the office and from 2.98~dB to 1.04~dB in the campus, and the reduction is more pronounced at the distant voxels. This is because the proposed map evaluates the paired directions of the BS and each VS at the test voxel itself, so that the predicted power shifts across the beam pairs as the user moves across the rays, whereas the benchmark schemes predict the powers of the fixed sweep beam pairs.

To illustrate the above results, Fig.~\ref{fig:aps} shows the beam-pair powers at a campus test voxel, i.e., the distant voxel with the lowest index in the first acquisition pattern of site A at $\beta=5\%$, where the best beam pair follows the direct path. The light-gray rows mark the AoA azimuths to which no user beam points, and each panel title gives the beam-selection loss. It is observed that the proposed map selects the best beam pair for both the sweep arrays and the larger arrays. In contrast, Kriging selects another BS beam in the same azimuth bin for the sweep arrays, and separable interpolation selects a BS beam in the adjacent azimuth bin for the larger arrays.

\subsection{Effect of Acquisition Ratio}\label{sec:sim-beta}
Fig.~\ref{fig:ratio} shows the mean beam-selection loss versus the acquisition ratio $\beta$. It is observed that the loss of all schemes decreases with $\beta$, and the proposed map achieves the lowest loss at all acquisition ratios. Moreover, the gain of the proposed map over the best benchmark scheme increases from 0.98~dB at $\beta=10\%$ to 4.89~dB at $\beta=2\%$. In particular, the mean loss of the proposed map at $\beta=2\%$ is lower than those of all benchmark schemes at $\beta=5\%$.

\subsection{Effect of Distance to Acquired Voxels}\label{sec:sim-dist}
Fig.~\ref{fig:spatial} shows the beam-selection loss over the test voxels for one acquisition pattern at site A of each scene. It is observed that Kriging incurs large losses over contiguous areas, whereas the proposed map maintains a small loss at most test voxels. In the office, the large losses of Kriging are mainly located around the BS. This is because the direct path is short around the BS, so that its directions observed at the acquired voxels deviate rapidly with the displacement across its ray according to Proposition~\ref{prop:reuse}.

Fig.~\ref{fig:dist} shows the mean beam-selection loss versus the distance from the test voxel to the nearest acquired voxel. It is observed that the loss of all schemes increases with the distance, while the gap between the proposed map and the best benchmark scheme widens over the distance bins, e.g., the loss of the proposed map is 3.70~dB for the distances in $[5D,10D)$, as compared to at least 10.54~dB for the benchmark schemes. Note that the last bin includes the test voxels at the distance of $5D$, which are not counted as the distant voxels in Table~\ref{tab:main}.

\subsection{Ablation Study}\label{sec:sim-abl}
To evaluate the contribution of each type of VS, we compare the proposed map with the following three variants.
\begin{itemize}
\item \emph{BS only:} Only the BS term is retained.
\item \emph{BS + image VSs:} The equivalent VSs are removed.
\item \emph{BS + equivalent VSs:} The image VSs are removed, and the equivalent VSs selected by (P5) restricted to the positive fractions are retained without regenerating them.
\end{itemize}
For these variants, the voxel coefficients are refitted and the extension is reselected. Fig.~\ref{fig:ablation} shows the mean beam-selection loss of the proposed map and its variants at $\beta=5\%$ for the sweep arrays, together with Kriging, i.e., the best benchmark.

For the sweep arrays, it is observed that the image VSs contribute most to the performance, whereas the equivalent VSs provide a further gain only when the measurements are sparse. First, BS only yields the highest loss. Second, the proposed map outperforms BS + equivalent VSs. Third, the proposed map and BS + image VSs achieve similar mean losses at $\beta=5\%$, where the LOO loss selects no equivalent VS for 8 of the 18 acquisition patterns. In contrast, the equivalent VSs provide a further gain at $\beta=2\%$, where 10.2 image VSs are found on average as compared to 13.1 at $\beta=5\%$. Specifically, the proposed map attains a 0.21~dB lower mean loss than BS + image VSs at $\beta=2\%$, with the 95\% CI $[0.06,0.38]$~dB.

\subsection{Performance for Other Arrays}\label{sec:sim-arr}
In this subsection, we apply the maps constructed from the measurements of the sweep arrays to the larger arrays at both ends without new measurements. As shown in Fig.~\ref{fig:arrays}, the proposed map attains a mean loss of 2.01~dB and a hit rate of 86.3\%, as compared to 12.16~dB and 17.9\% for separable interpolation. This is because separable interpolation only remaps the beam powers of the sweep beams at each end. Compared with the sweep arrays, the loss of the proposed map increases from 1.05~dB to 2.01~dB, which is consistent with the smaller tolerable errors of the VS locations for narrower beams in~\eqref{eq:vsbound} and~\eqref{eq:aodbound}. In addition, BS + image VSs attains a slightly lower loss than the proposed map, whereas BS only and BS + equivalent VSs incur much higher losses.%

\section{Conclusion}\label{sec:conc}
This paper studied the construction of a double-directional angular CKM from the beam-pair powers measured at sparse locations. A VS-based approach was proposed, in which the direct and reflected paths were modeled by the BS and the image VSs with reflection matrices, and the other paths were modeled by equivalent VSs with fixed AoDs. Based on this model, a ray-guided extension method was developed to predict the power of each path at unmeasured locations, which yielded a nonnegative double-directional APS applicable to other arrays. Moreover, an algorithm was proposed that locates the image VSs by matching the candidate locations to all measurements jointly and places the equivalent VSs from the residual power. Ray-tracing results in an indoor office and an outdoor campus showed that the proposed map achieved a much lower beam-selection loss than the interpolation and neural-field benchmark schemes at all tested acquisition ratios. Moreover, the proposed map was applied to larger arrays at both ends without new measurements and achieved a much lower loss than separable interpolation. The evaluation was limited to noise-free ray-tracing data in two scenes with vertical walls and known heights of the horizontal surfaces, which were also used for the development of the algorithm, and the extension to measured data with noise and to more general environments is left for future work.

\appendices
\section{Proof of Proposition~\ref{prop:cross}}\label{app:cross}
Let $\vct\delta_m=\vct x_{im}-\vct x_i$. When the user moves from $\vct x_i$ to $\vct x_{im}$, the length of path $\ell$ changes by $-\vct u_\ell^\T\vct\delta_m$ under the planar-wavefront assumption, so that $b_\ell(\vct x_{im})=b_\ell(\vct x_i)e^{\jmath2\pi\vct u_\ell^\T\vct\delta_m/\lambda}$. Since the beam responses are constant in the voxel, $\psi_{pq\ell}$ and $\psi_{pq\ell'}$ do not depend on $m$. Thus, the contribution of the two paths to~\eqref{eq:cross} is given by $2\,{\rm Re}\{\chi_{i\ell\ell'}\,b_\ell(\vct x_i)b_{\ell'}^*(\vct x_i)\,\psi_{pq\ell}\psi_{pq\ell'}^*\}$, whose magnitude is at most $2|b_\ell b_{\ell'}||\chi_{i\ell\ell'}||\psi_{pq\ell}||\psi_{pq\ell'}|$. Since $|\psi_{pq\ell}|^2=g_{{\rm r},p}(\vct u_\ell)g_{{\rm t},q}(\vct d_\ell)$, this gives~\eqref{eq:crossbound}.

Let $z_m=e^{\jmath2\pi(\vct u_\ell-\vct u_{\ell'})^\T\vct\delta_m/\lambda}$. Since $\vct\delta_m$ is uniformly distributed in the cube $[-D/2,D/2]^3$ spanned by the three edges of the voxel, its three components along the edges are independent, and $\mathbb E[z_m]=\prod_{j=1}^3\frac1D\int_{-D/2}^{D/2}e^{\jmath2\pi\xi_jy}\,\mathrm d y=\kappa$, which is real. Since the sample points are independent, $\mathbb E[z_mz_{m'}^*]=\kappa^2$ for $m\neq m'$ and $|z_m|=1$, so that $\mathbb E|\chi_{i\ell\ell'}|^2=\frac1{M^2}\sum_{m,m'}\mathbb E[z_mz_{m'}^*]=\kappa^2+(1-\kappa^2)/M$.

\section{Proof of Proposition~\ref{prop:ident}}\label{app:ident}
The reflection point is $\vct p=\vct t+\rho_{\rm t}\vct d=\vct x+\rho_{\rm x}\vct u$. Taking the inner products of this identity with $\vct d$ and $\vct u$ gives $\rho_{\rm t}=\vct d^\T\vct v+\rho_{\rm x}\cos\vartheta$ and $\rho_{\rm t}\cos\vartheta=\vct u^\T\vct v+\rho_{\rm x}$, whose solution is~\eqref{eq:ab}, since $\sin\vartheta>0$. Since reflection preserves lengths, $\vct s=\vct x+(\rho_{\rm x}+\rho_{\rm t})\vct u$. For general nonparallel directions, setting the derivatives of $\|\vct x+\rho_{\rm x}\vct u-\vct t-\rho_{\rm t}\vct d\|^2$ with respect to $\rho_{\rm x}$ and $\rho_{\rm t}$ to zero gives the same two equations, so that~\eqref{eq:ab} gives the closest points of the two lines.

In the plane of the path, consider the triangle with the vertices $\vct t$, $\vct x$, and $\vct p$, and let $\phi_{\rm t}$ and $\phi_{\rm x}$ denote its interior angles at $\vct t$ and $\vct x$. Since $\vct t-\vct p=-\rho_{\rm t}\vct d$ and $\vct x-\vct p=-\rho_{\rm x}\vct u$, the interior angle at $\vct p$ is $\vartheta=\pi-\phi_{\rm t}-\phi_{\rm x}$. By the law of sines, $\rho_{\rm x}=\|\vct v\|\sin\phi_{\rm t}/\sin\vartheta$ and $\rho_{\rm t}=\|\vct v\|\sin\phi_{\rm x}/\sin\vartheta$. With $\vct t$, $\vct x$, and $\vct d$ fixed, an in-plane perturbation of $\vct u$ by $\delta_{\rm u}$ changes $\phi_{\rm x}$ by $\pm\delta_{\rm u}$ and $\vartheta$ by $\mp\delta_{\rm u}$. Differentiating gives $\partial\rho_{\rm t}/\partial\phi_{\rm x}=\|\vct v\|\sin(\phi_{\rm x}+\vartheta)/\sin^2\vartheta=\rho_{\rm x}/\sin\vartheta$ and $\partial\rho_{\rm x}/\partial\phi_{\rm x}=\rho_{\rm x}\cot\vartheta$, so that $\partial\rho/\partial\phi_{\rm x}=\rho_{\rm x}(1+\cos\vartheta)/\sin\vartheta=\rho_{\rm x}\cot(\vartheta/2)$. By symmetry, $\partial\rho_{\rm x}/\partial\phi_{\rm t}=\rho_{\rm t}/\sin\vartheta$ and $\partial\rho/\partial\phi_{\rm t}=\rho_{\rm t}\cot(\vartheta/2)$. The triangle inequality then gives~\eqref{eq:depthsens} and~\eqref{eq:rhoxsens}.

\section{Proof of Proposition~\ref{prop:reuse}}\label{app:reuse}
The orthogonal matrix $-\vct R_k^\T$ in~\eqref{eq:vsangles} preserves angles, so that the AoD and the AoA change by the same angle $\varphi_k$, which is the angle at $\vct s_k$ of the triangle with the vertices $\vct s_k$, $\vct x_r$, and $\vct x_i$. Since $\bar\Delta_k$ is the distance from $\vct x_i$ to the line through $\vct s_k$ and $\vct x_r$, we have $\bar\Delta_k=\rho_k(\vct x_i)\sin\varphi_k$. Moreover, by the law of sines, $\sin\varphi_k=\|\vct x_i-\vct x_r\|\sin\phi/\rho_k(\vct x_r)=\|\vct x_i-\vct x_r\|\sin\phi'/\rho_k(\vct x_i)$, where $\phi$ and $\phi'$ denote the interior angles at $\vct x_i$ and $\vct x_r$, respectively, which gives the inequality in~\eqref{eq:reusebound}. If $\|\vct x_i-\vct x_r\|<\max\{\rho_k(\vct x_r),\rho_k(\vct x_i)\}$, $\varphi_k$ is not the largest angle of the triangle and is thus acute. Similarly, $\gamma_k$ is the angle at $\vct x_i$ of the triangle with the vertices $\vct x_i$, $\vct s_k$, and $\vct s_k+\delta\vct s$, whose opposite side has the length $\|\delta\vct s\|$. By the law of sines, $\sin\gamma_k=\|\delta\vct s\|\sin\phi''/\rho_k(\vct x_i)$, where $\phi''$ denotes the interior angle at $\vct s_k+\delta\vct s$, which gives~\eqref{eq:vsbound}. Since $\|\delta\vct s\|<\rho_k(\vct x_i)$, $\gamma_k$ is not the largest angle of the triangle and is thus acute. For a single-reflection VS, let $\tilde\gamma_k$ denote the angle between the normals $\vct n(\vct s_k)$ and $\vct n(\vct s_k+\delta\vct s)$, which is the angle at $\vct t$ of the triangle with the vertices $\vct t$, $\vct s_k$, and $\vct s_k+\delta\vct s$. By the same argument, $\tilde\gamma_k$ is acute and satisfies~\eqref{eq:aodbound}. Since the product $\vct R(\vct s_k+\delta\vct s)\vct R(\vct s_k)$ is a rotation by the angle $2\tilde\gamma_k$, the perturbed reflection matrix rotates the predicted AoD by at most $2\tilde\gamma_k$ in addition to the AoA error $\gamma_k$.


\begin{thebibliography}{99}
\bibitem{zeng2021toward} Y. Zeng and X. Xu, ``Toward environment-aware {6G} communications via channel knowledge map,'' \emph{IEEE Wireless Commun.}, vol. 28, no. 3, pp. 84--91, Jun. 2021.
\bibitem{zeng2024tutorial} Y. Zeng \emph{et al.}, ``A tutorial on environment-aware communications via channel knowledge map for {6G},'' \emph{IEEE Commun. Surveys Tuts.}, vol. 26, no. 3, pp. 1478--1519, Jul.--Sep. 2024.
\bibitem{ren2026construction} Z. Ren \emph{et al.}, ``Channel knowledge map construction: Recent advances and open challenges,'' \emph{IEEE Wireless Commun.}, early access, May 2026, doi: 10.1109/MWC.2026.3668205.
\bibitem{bi2019engineering} S. Bi, J. Lyu, Z. Ding, and R. Zhang, ``Engineering radio maps for wireless resource management,'' \emph{IEEE Wireless Commun.}, vol. 26, no. 2, pp. 133--141, Apr. 2019.
\bibitem{zhang2021radiomap} S. Zhang and R. Zhang, ``Radio map-based {3D} path planning for cellular-connected {UAV},'' \emph{IEEE Trans. Wireless Commun.}, vol. 20, no. 3, pp. 1975--1989, Mar. 2021.
\bibitem{wu2022hybrid} D. Wu, Y. Zeng, S. Jin, and R. Zhang, ``Environment-aware hybrid beamforming by leveraging channel knowledge map,'' \emph{IEEE Trans. Wireless Commun.}, vol. 23, no. 5, pp. 4990--5005, May 2024.
\bibitem{dai2024prototype} Z. Dai \emph{et al.}, ``Prototyping and experimental results for environment-aware millimeter wave beam alignment via channel knowledge map,'' Mar. 2024, arXiv:2403.08200.
\bibitem{guo2025neural} K. Guo, Y. Zhong, X. Tong, J. Lyu, and R. Zhang, ``Neural beam field for spatial beam {RSRP} prediction,'' Aug. 2025, arXiv:2508.06956.
\bibitem{wang2026radiodiff} X. Wang, J. Huang, and N. Cheng, ``{RadioDiff-v2}: Generative angular radio maps for multi-beam selection and localization,'' Jul. 2026, arXiv:2607.08045.
\bibitem{steinbauer2001double} M. Steinbauer, A. F. Molisch, and E. Bonek, ``The double-directional radio channel,'' \emph{IEEE Antennas Propag. Mag.}, vol. 43, no. 4, pp. 51--63, Aug. 2001.
\bibitem{giordani2019tutorial} M. Giordani, M. Polese, A. Roy, D. Castor, and M. Zorzi, ``A tutorial on beam management for {3GPP NR} at mmWave frequencies,'' \emph{IEEE Commun. Surveys Tuts.}, vol. 21, no. 1, pp. 173--196, 1st Quart. 2019.
\bibitem{romero2022radiomap} D. Romero and S.-J. Kim, ``Radio map estimation: A data-driven approach to spectrum cartography,'' \emph{IEEE Signal Process. Mag.}, vol. 39, no. 6, pp. 53--72, Nov. 2022.
\bibitem{ha2024radio} T. N. Ha, D. Romero, and R. L\'opez-Valcarce, ``Radio maps for beam alignment in mmWave communications with location uncertainty,'' in \emph{Proc. IEEE VTC2024-Spring}, Singapore, Jun. 2024.
\bibitem{va2018inverse} V. Va, J. Choi, T. Shimizu, G. Bansal, and R. W. Heath, Jr., ``Inverse multipath fingerprinting for millimeter wave V2I beam alignment,'' \emph{IEEE Trans. Veh. Technol.}, vol.~67, no.~5, pp. 4042--4058, May 2018.
\bibitem{yun2015raytracing} Z. Yun and M. F. Iskander, ``Ray tracing for radio propagation modeling: Principles and applications,'' \emph{IEEE Access}, vol. 3, pp. 1089--1100, Jul. 2015.
\bibitem{hoydis2023sionna} J. Hoydis \emph{et al.}, ``{Sionna RT}: Differentiable ray tracing for radio propagation modeling,'' in \emph{Proc. IEEE GLOBECOM Workshops}, Dec. 2023, pp. 317--321.
\bibitem{levie2021radiounet} R. Levie, \c{C}. Yapar, G. Kutyniok, and G. Caire, ``{RadioUNet}: Fast radio map estimation with convolutional neural networks,'' \emph{IEEE Trans. Wireless Commun.}, vol. 20, no. 6, pp. 4001--4015, Jun. 2021.
\bibitem{wang2025radiodiff} X. Wang \emph{et al.}, ``{RadioDiff}: An effective generative diffusion model for sampling-free dynamic radio map construction,'' \emph{IEEE Trans. Cogn. Commun. Netw.}, vol. 11, no. 2, pp. 738--750, Apr. 2025.
\bibitem{fu2025ckmdiff} S. Fu \emph{et al.}, ``{CKMDiff}: A generative diffusion model for {CKM} construction via inverse problems with learned priors,'' Apr. 2025, arXiv:2504.17323.
\bibitem{zhao2023nerf2} X. Zhao, Z. An, Q. Pan, and L. Yang, ``{NeRF2}: Neural radio-frequency radiance fields,'' in \emph{Proc. ACM MobiCom}, Oct. 2023, Art. no. 27, pp. 1--15.
\bibitem{lu2024newrf} H. Lu, C. Vattheuer, B. Mirzasoleiman, and O. Abari, ``{NeWRF}: A deep learning framework for wireless radiation field reconstruction and channel prediction,'' in \emph{Proc. Int. Conf. Mach. Learn.}, Jul. 2024, pp. 33147--33159.
\bibitem{wen2025wrfgsplus} C. Wen, J. Tong, Y. Hu, Z. Lin, and J. Zhang, ``Neural representation for wireless radiation field reconstruction: A {3D} Gaussian splatting approach,'' \emph{IEEE Trans. Wireless Commun.}, early access, Nov. 19, 2025, doi: 10.1109/TWC.2025.3631663.
\bibitem{zhao2026beamckmdiff} L. Zhao, Y. Wang, X. Wang, Z. Fei, and Y. Zeng, ``{BeamCKMDiff}: Beam-aware channel knowledge map construction via diffusion transformer,'' in \emph{Proc. IEEE INFOCOM}, May 2026, pp. 1--6.
\bibitem{mo2024aodmap} R. Mo, Y. Pei, S. Sun, A. B. Premkumar, and N. V. Venkatarayalu, ``Deep machine learning-based {AoD} map and {AoA} map construction for wireless networks,'' in \emph{Proc. IEEE VTC2024-Spring}, 2024, doi: 10.1109/VTC2024-Spring62846.2024.10683141.
\bibitem{lou2025wgnn} Z. Lou \emph{et al.}, ``{wGNN}-based sparse channel angle map construction for {MIMO} downlink systems,'' in \emph{Proc. Int. Conf. Comput., Big Data, Artif. Intell. (ICCBD+AI)}, 2025, doi: 10.1109/ICCBDAI66607.2025.11388900.
\bibitem{zhou2025biwgs} J. Zhou \emph{et al.}, ``{6D} channel knowledge map construction via bidirectional wireless Gaussian splatting,'' Oct. 2025, arXiv:2510.26166.
\bibitem{sun2025scatterer} H. Sun, L. Zhu, and R. Zhang, ``Channel gain map estimation for wireless networks based on scatterer model,'' \emph{IEEE Trans. Wireless Commun.}, vol. 24, no. 8, pp. 7012--7028, Aug. 2025.
\bibitem{sun2026channel} H. Sun, L. Zhu, J. Xu, and R. Zhang, ``Channel gain map estimation based on {3-D} virtual scatterer model,'' \emph{IEEE Trans. Wireless Commun.}, vol. 25, pp. 15741--15757, Apr. 2026.
\bibitem{sun2026reconstruction} H. Sun, L. Zhu, J. Xu, and R. Zhang, ``Channel gain map reconstruction based on virtual scatterer model,'' Feb. 2026, arXiv:2602.12602.
\bibitem{ma2026x2x} H. Ma, Z. Ren, J. Xu, and R. Zhang, ``{X2X} channel gain map estimation based on bidirectional virtual scatterer model,'' \emph{IEEE Wireless Commun. Lett.}, vol. 15, 2026, doi: 10.1109/LWC.2026.3739567.
\bibitem{ren2026vsaps} Z. Ren, H. Ma, Z. Ye, and R. Zhang, ``Image-source-based virtual scatterer modeling for angular channel knowledge map construction,'' submitted to \emph{IEEE Trans. Wireless Commun.}, 2026.
\bibitem{lee1985estimate} W. C. Y. Lee, ``Estimate of local average power of a mobile radio signal,'' \emph{IEEE Trans. Veh. Technol.}, vol. 34, no. 1, pp. 22--27, Feb. 1985.
\bibitem{allen1979image} J. B. Allen and D. A. Berkley, ``Image method for efficiently simulating small-room acoustics,'' \emph{J. Acoust. Soc. Am.}, vol. 65, no. 4, pp. 943--950, Apr. 1979.
\bibitem{shahmansoori2018position} A. Shahmansoori, G. E. Garcia, G. Destino, G. Seco-Granados, and H. Wymeersch, ``Position and orientation estimation through millimeter-wave {MIMO} in {5G} systems,'' \emph{IEEE Trans. Wireless Commun.}, vol. 17, no. 3, pp. 1822--1835, Mar. 2018.
\bibitem{mendrzik2019harnessing} R. Mendrzik, H. Wymeersch, G. Bauch, and Z. Abu-Shaban, ``Harnessing {NLOS} components for position and orientation estimation in {5G} millimeter wave {MIMO},'' \emph{IEEE Trans. Wireless Commun.}, vol. 18, no. 1, pp. 93--107, Jan. 2019.
\bibitem{lawson1995nnls} C. L. Lawson and R. J. Hanson, \emph{Solving Least Squares Problems}. Philadelphia, PA, USA: SIAM, Jan. 1995.
\bibitem{nelder1965simplex} J. A. Nelder and R. Mead, ``A simplex method for function minimization,'' \emph{Comput. J.}, vol. 7, no. 4, pp. 308--313, Jan. 1965.
\bibitem{osm} OpenStreetMap contributors, ``OpenStreetMap,'' [Online]. Available: https://www.openstreetmap.org, building footprints accessed via the Overture Maps release 2026-10-21.0.
\end{thebibliography}
\end{document}